\documentclass[lettersize,journal]{IEEEtran}
\IEEEoverridecommandlockouts
\usepackage{cite}
\usepackage{amsmath,amssymb,amsfonts}
\usepackage{graphicx}
\usepackage{textcomp}
\usepackage{stfloats}
\usepackage{xcolor}
\usepackage{multirow}
\usepackage{subfigure}
\usepackage{makecell}
\usepackage{upgreek}
\usepackage{booktabs}
\usepackage{mdwmath}
\usepackage{mdwtab}
\usepackage{lettrine}
\usepackage{lipsum}
\usepackage{mathtools, cuted}
\usepackage[ruled,linesnumbered,vlined]{algorithm2e}
\usepackage{cuted}
\usepackage{array}
\usepackage{url}
\usepackage{verbatim}
\usepackage{threeparttable}
\usepackage[
colorlinks=true,
linkcolor=blue, 
citecolor=blue, 
urlcolor=blue  
]{hyperref}
\begin{document}
\title{Generalized Lambertian Models for LEDs in Visible Light Positioning}	
\author{Shuojin Huang,~\IEEEmembership{Student Member,~IEEE},
		Zaichen Zhang,~\IEEEmembership{Senior Member,~IEEE},~Yuanbo Liu,~\IEEEmembership{Student Member,~IEEE},~Han Zhang,~Kehan Zhang,~Bingcheng Zhu,~\IEEEmembership{Senior Member,~IEEE}
		\vspace{-1em}
\thanks{
	S. Huang, B. Zhu, Z. Zhang, Y. Liu and H. Zhang are with National Mobile Communications Research Laboratory, Frontiers Science Center for Mobile Information Communication and Security, Southeast University, Nanjing 210096, China.
	B. Zhu, Z. Zhang and H. Zhang  are also with the Purple Mountain Laboratories, Nanjing 211111, China. K. Zhang is with the Pervasive Communication Research Center, Purple Mountain Laboratory, Nanjing 211111, China.}
	\thanks{B. Zhu is the corresponding author (e-mail: zbc@seu.edu.cn).} 
	}
\markboth{Journal of \LaTeX\ Class Files,~Vol.~X, No.~X, March~2026}%
{Shell \MakeLowercase{\textit{et al.}}: }
\IEEEaftertitletext{\vspace{-1.8\baselineskip}}
\maketitle
	
\begin{abstract}
The traditional Lambertian model is famous for characterizing LED radiation patterns in visible light positioning (VLP) systems, but its oversimplified form results in mismatches to the real LED behaviors, thereby reducing positioning accuracy.
To address this issue, we propose two generalized Lambertian models that employ abundant parameters to accurately characterize the non-ideal radiation patterns. 
Based on these models, we develop a novel angle-of-arrival (AOA) estimation scheme, which is subsequently integrated into a 3D positioning algorithms where only one photodiode is employed. To evaluate their performance, we derive closed-form expressions for both the AOA and the positioning error, enabling us to characterize the positioning error distribution and derive the Cramér-Rao bound. Simulation results demonstrate that the proposed model reduces the fitting error of radiation pattern compared to the traditional models. Moreover, an experimental prototype featuring a triple-lens LED array and a photodiode is developed in a 2$\times$2$\times$3.4 m$^3$ space. Experimental results demonstrate that the proposed models lead to a 6.8 cm average positioning error, 
whereas the traditional Lambertian model escalates the error up to 1.6 m.
This work provides insights for more versatile LED radiation pattern modeling and more precise VLP.
\end{abstract}
	
\begin{IEEEkeywords}
Cramér-Rao bound, generalized lambertian model, light-emitting diode, optical wireless communications, radiation pattern, visible light positioning.
\end{IEEEkeywords}

\section{Introduction}
\IEEEPARstart{H}{igh}-precision localization has emerged as a cornerstone of the sixth-generation (6G) wireless network architecture, serving as a significant component for integrated sensing and communication (ISAC) applications \cite{zhu2024enabling, liu2022integrated}.
Specifically, accurate indoor positioning systems (IPSs) are indispensable for diverse ISAC scenarios, such as intelligent manufacturing, multi-robot coordination, and augmented reality navigation \cite{singh2024systematic}.
Traditional radio frequency (RF)-based positioning technologies, including Wi-Fi, Bluetooth, and ultra-wideband (UWB), have become the predominant solutions for indoor positioning due to their mature infrastructures and non-line-of-sight propagation characteristics \cite{zafari2019survey}.
However, RF-based positioning is subject to intrinsic physical limitations in indoor environments \cite{boulogeorgos2016effects}. Severe multipath fading and shadowing effects degrade the reliability of received signals. Besides, the increasingly congested RF spectrum introduces significant electromagnetic interference (EMI), reducing the localization accuracy \cite{tusha2024interference}. These challenges necessitate the exploration of higher frequency bands.
To overcome these limitations, visible light positioning (VLP) has emerged as a compelling solution by exploiting the vast, license-free optical spectrum. It offers inherent EMI immunity and minimized multipath effects via line-of-sight propagation, while ensuring high energy efficiency and low implementation complexity \cite{zhu2024survey, ma2023robust}.

In VLP systems, the positioning algorithms are primarily categorized into time of arrival (TOA), time difference of arrival (TDOA), received signal strength (RSS), and angle of arrival (AOA).
TOA and TDOA methods estimate the link distances through signal propagation time, and thus they impose significant hardware burdens due to the need for nanosecond-level synchronization and Gsps-level sampling rates \cite{christopher2021characterizing}. 
RSS-based schemes estimate the link distances through the ratios of transmitted and received powers, namely pathloss.
However, their accuracy is often compromised by transmitter power fluctuations. Specifically, temperature variations can lead to random power fluctuations exceeding 10 percent \cite{canale2015study}.
To circumvent these limitations, AOA-based positioning has emerged as a promising solution, leveraging spatial signal characteristics to circumvent stringent synchronization and accurate pathloss measurement \cite{yasir2014indoor, zhang2017pulsar, shi2024simultaneous}. 
Consequently, some research has been conducted to enhance AOA-based VLP systems \cite{yasir2016indoor}.

For AOA-based VLP systems, hardware design has a significant impact on the precision. A simple positioning architecture uses a light-emitting diode (LED) transmitter paired with a hybrid receiver consisting of a photodiode (PD) and inertial measurement units (IMUs) \cite{kim2022single}. Although sensor fusion improves reliability, IMUs suffer from static drift and external noise such as magnetic interference and physical vibrations in indoor scenarios, which accumulates positioning errors over time, leading to long-term drift.
Alternative optical-only receiver architectures can mitigate these physical limitations.
First, image sensor-based positioning systems leverage the rolling shutter effect of cameras for LED identification to achieve high-accuracy AOA estimation \cite{wu2019visible}. However, these cameras restrict high-mobility positioning because their frame rates are generally below 60 Hz, and their field of view (FOV) is less than 30 degrees, and their image processing algorithms have high computational complexity \cite{yang2021multi}.
Second, quadrant PD receivers utilize differential sensing to obtain high angular resolution \cite{aparicio2019visible}. These QPD receivers offer MHz bandwidth and microsecond-level latency, and provide a wider FOV of approximately 60 degrees compared to cameras. However, they require precise zero-point calibration whenever the background light changes, which makes them difficult to maintain.
Third, tilted PD arrays exploit spatial diversity to achieve centimeter-level positioning and milliradian posture estimation accuracy \cite{zhu2019optimal, zhu2017three, zhang2023beacon}. These tilted PDs inherit MHz level response and low latency, but their effective FOV remains constrained by the tilted arrangement. Furthermore, this tilted structure requires complicated calibration and increases receiver size, making it difficult for practical applications. \cite{wang2017indoor}.
All these existing VLP receivers are unreliable, complicated or expensive. Therefore, a VLP system featuring high precision and low hardware complexity is in great demand.

In addition to hardware design, channel model optimization also has a significant impact on the precision of the VLP systems.
Previous studies proposed various mathematical models to accurately characterize transmitter radiation patterns \cite{kahn1997wireless}. The traditional Lambertian model (LAM) remains the most popular choice because of its parameter simplicity. However, diverse commercial LED products exhibit unique physical shapes that the LAM cannot accurately characterize.
For instance, the GD-CSBRM LED \cite{ams-osram2025gdcsrm2} exhibits a batwing radiation pattern, where the peak intensity shifts from the vertical direction to 30 degrees. This unique radiation pattern significantly reduces the hotspot effect, improves lighting uniformity, and expands the illumination coverage area \cite{sun2009analysis}.
Similarly, the KW-SITQA1 LED \cite{ams-osram2026kwsitqa1} exhibits an increasing radiation intensity with a larger radiation angle. This LED is designed for a low-profile, homogeneous backlighting. This unconventional physical structure demonstrates an increasing monotonicity, directly contradicting the monotonically decreasing nature of the traditional LAM.
Therefore, developing new models to fit various radiation patterns has become an urgent need.
Recently, numerous enhanced and generalized models have been proposed to characterize the radiation patterns of off-the-shelf LEDs \cite{ding2016indoor, cossu2011visible, moreno2008modeling}. A Gaussian model was proposed to characterize the vehicles headlight radiation patterns in \cite{alsalami2021impact}. Similarly, an improved analytic mixed Gaussian model was proposed for bent organic LED panels in \cite{chen2017oled}. These two models offered superior precision for radiation patterns compared with the LAM. However, they are tailored for specific sources and lack generalizability.
To improve the generalizability of characterization model, a more generalized model based on the radiation angle and the lens shape of LED was proposed in \cite{yang2014three}. However, the model included too few parameters to accurately capture radiation patterns.
Therefore, a generalized and accurate LED radiation model is needed. Besides, the balance between modeling accuracy and analytical tractability, as well as the theoretical impact of various radiation patterns on positioning accuracy, remain unexplored.

In this work, we proposed two generalized Lambertian radiation models for various LEDs. Based on the proposed models, we propose AOA estimation and 3D positioning algorithms and derive the closed-form mean square error (MSE) distribution and the Cramér-Rao bound (CRB) for positioning error.
Compared with the existing VLP systems, the main contributions of this VLP scheme are summarized as follows:
\begin{itemize}
	\item 
	The proposed generalized Lambertian models with flexible parameters are sufficiently versatile to characterize the real off-the-shelf LED products.
	\item 
	Based on the two proposed models, the accurate AOA estimation algorithms are developed and lead to precise 3D positioning algorithms.
	
	\item 
	Closed-form MSE and CRB expressions are derived for AOA and positioning errors to evaluate the precision.
\end{itemize}

This paper is organized as follows. In Section \ref{II}, we introduce the proposed generalized Lambertian models. In Section \ref{III}, we propose the AOA estimation algorithms based on the LED intensity ratios associated with the new models. Section \ref{IV} presents the positioning algorithms based on the AOA estimation in 3D scenarios. Section \ref{V} illustrates error analysis of AOA and positioning. Section \ref{VI} presents some numerical simulations. Section \ref{VII} presents experimental results. Finally, Section \ref{VIII} draws some concluding remarks.

\section{System Model}\label{II}

\begin{figure*}[t]
	\centering
	\includegraphics[scale=0.58]{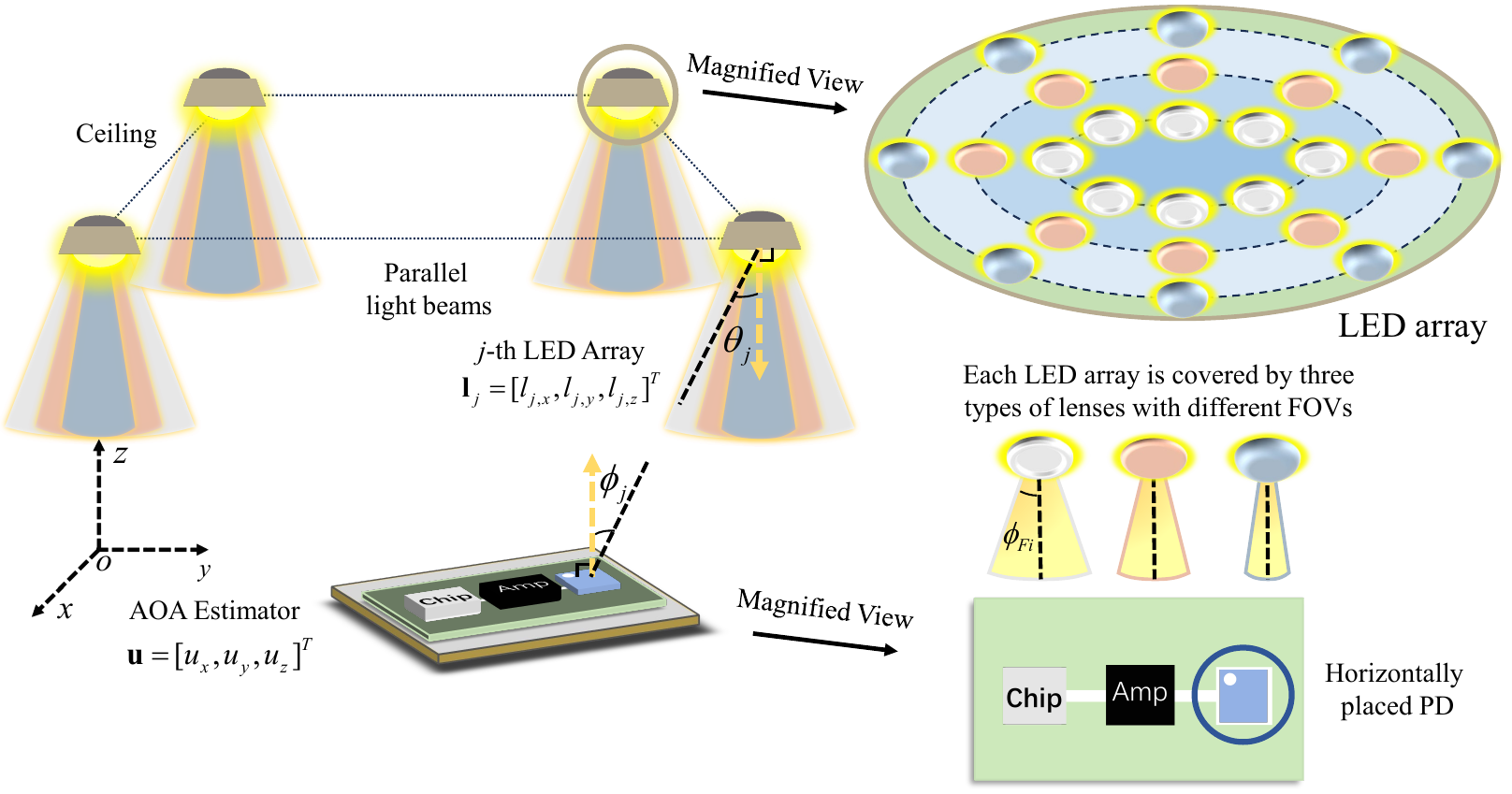}
	\caption{System overview. LED arrays with distinct lenses configurations and a single PD-based AOA estimator.}
	\label{VLP_sys}
	\vspace{-15 pt}
\end{figure*}

\subsection{Lambertian Model and the Received Signal}

In VLP systems, PDs' received signal power $P_r$ is traditionally expressed with the LAM as 
\begin{equation}\label{II-0.1}
	P_r=\underbrace{P_t\frac{A_e(m+1)}{2\pi d^2}}_{P_{\max}}  \cos^m(\theta)\cos(\phi)
	=P_{\max}G(\theta)\cos(\phi)
\end{equation}
where $P_t$ is the transmission power; $A_e$ is the efficient received area of the PD; $d$ is the distance between the LED array and the receiver; $\theta$ and $\phi$ are the LED's radiation angle and PD's incident angle respectively, as shown in Fig. \ref{VLP_sys}. $\theta=\phi$ is satisfied when the PD's normal vector is parallel to that of the LED. $P_{\max}$ is the maximum received power when $\phi=0^\circ$, or equivalently, when the light direction is perpendicular to the PD surface. $G(\theta)$ is the LED's radiation pattern, which is expressed as
\begin{equation}\label{II-0.2}
	G(\theta)=\cos^m(\theta)
\end{equation} 
when it follows the LAM in \cite{cossu2011visible}, and $m=-\ln2/\ln(\cos\theta_{1/2})$ is the Lambertian coefficient, and $\theta_{1/2}$ is the semi-angle at half power of an LED.
Each PD receives the light and converts the received optical signal power into electrical signals, and the converted photocurrent $\hat{s}$ with noise can be expressed as
\begin{equation}\label{II-0.3}
	\begin{split}
		\hat{s} &= s+n_s 
				=  R_p P_{\max}\cos(\phi) \cos^m(\theta) + n_s  \\
			    &= P_t \underbrace{R_p \frac{A_e(m+1)}{2\pi d^2} \cos(\phi)}_{G_{\max}} G(\theta) +n_s, (0 \leq \theta \leq \theta_F)
	\end{split}
\end{equation}	
where $s$ is the PD's received photocurrent without noise. $n_s\sim\mathcal{N}(0,\sigma^2_s)$ is a Gaussian random variable (RV) that models the additive thermal noise; $R_p$ is the conversion efficiency from optical power to electrical current; $G_{\max}$ is the maximum concentrator photocurrent gain when $P_t$ = 1 $\mathrm{W}$ and $\theta=0^\circ$, which characterizes the convergence effect of the lens; $\theta_F$ is the FOV of the LED, and any radiation light signal from beyond $\theta_F$ is negligible. 
\subsection{Generalized Lambertian Models}

The radiation model of a LED transmitter is widely approximated by the LAM in \eqref{II-0.2}. 
However, the diversity of LED products, tailored for varied purposes like uniform lighting or backlighting, renders the LAM unsuitable for accurate modeling.
By embedding flexible parameters, we propose two generalized LED radiation models to characterize the multi-lens LED array.
\subsubsection{Trigonometric Polynomial Model (TPM)}
Inspired by the classic radiation model---Lambertian model in \eqref{II-0.2}, the generalized LED radiation models incorporate more polynomials of $\cos(\theta)$, and the LED radiation pattern $G_{T}(\theta)$ can be fitted by the proposed TPM as
 \begin{equation}\label{II-0.4}
 	\begin{split}
 		G_{T}(\theta)=\alpha_{T}\cos^{2t}(\theta)+\beta_{T}&\cos^{t}(\theta)+\gamma_{T},\,\,
 		\theta \in [0,\frac{\pi}{2}]
 	\end{split}
 \end{equation} 
where $\alpha_{T}, \beta_{T}, \gamma_{T}, t$ are the fitting coefficients. The proposed TPM in \eqref{II-0.4} specializes to the classic LAM in \eqref{II-0.2} when $ \beta_{T}=1, \alpha_{T} = \gamma_{T}=0$.

\subsubsection{Exponential Polynomial Model (EPM)}
Inspired by the work in \cite[eq. 15]{kim2012indoor}, the radiation models of LEDs are characterized by exponential polynomials. Based on this insight, the EPM is proposed to characterize the radiation patterns of LEDs as
\begin{equation}\label{II-0.5}
	\begin{split}
		G_{E}(\theta)=\alpha_{E}\mathrm{exp}(2k\theta)+\beta_{Ei}\mathrm{exp}(k\theta)+\gamma_{E}, \,\,
		\theta \in [0,\frac{\pi}{2}]
	\end{split}
\end{equation}
where $\alpha_{E}, \beta_{E}, \gamma_{E}, k$ are the fitting coefficients. All the LED parameters and fitting model parameters are determined once the lenses covering the LEDs are determined.

\subsection{Target of the VLP System}

In Fig. \ref{VLP_sys}, we plot the architecture of the proposed VLP system with the beacon LED arrays and the target receiver. $J$ beacon LED arrays are deployed on the ceiling and the 3D coordinates of the $j$th LED array are denoted by a 3$\times$1 vector $\mathbf{l}_j=[l_{j,x},l_{j,y},l_{j,z}]^T$, where $[\cdot ]^T$ denotes the transpose operation and the LED arrays share the same height $l_{z}$. Each LED array is composed with $I$ types of LEDs with different lenses and $i=1,2,3$ is the index of lens types. Different radiation patterns can be characterized by the proposed generalized LED radiation models. $\theta_j$ is the radiation angle associated with the LED array\footnote{Strictly speaking, the radiation angle from $i$th lens in the $j$th LED array should be written as $\theta_{i,j}$. However, LEDs in one array are generally sufficiently crowded and thus we have $\theta_{i,j} \approx \theta_j$ for simplification.}. 
The receiver is composed of a PD, an amplifier and a signal processing chip, whose 3D coordinates are denoted by 3$\times $1 vector $\mathbf{u}=[u_x,u_y,u_z]^T$. The PD is horizontally placed and the incident angle from the LED array is $\phi_j$. Since the PD and the LED arrays have parallel normal vectors, we obtain $\theta_j=\phi_j$ and use the radiation angle $\theta_j$ to estimate the receiver.

The photocurrents $\hat{s}_{i,j}$ in \eqref{II-0.6a} and \eqref{II-0.6b} on the top of the next page correspond to the $i$th type of LED on the $j$th LED array, where the normalized radiation pattern gains are characterized by $G_{Ti}(\theta)$ and $G_{Ei}(\theta)$ in \eqref{II-0.4} and \eqref{II-0.5}, respectively. By utilizing the known model parameters, $\alpha_{Ti}, \beta_{Ti}, \gamma_{Ti}, t$ for the TPM and $\alpha_{Ei}, \beta_{Ei}, \gamma_{Ei}, k$ for the EPM, the radiation angles $\theta_j$ can be solved from either \eqref{II-0.6a} or \eqref{II-0.6b}. Ultimately, the target of the proposed VLP system is to estimate the  receiver coordinates $\mathbf{u}$ through these estimated radiation angles $\theta_j$ from multiple LED arrays.
\begin{figure*}[t]
	\centering
	\begin{subequations}
		\begin{equation}\label{II-0.6a}
			\hat{s}_{i,j}(\theta_j)=P_\mathrm{t}G_{\max,i}G_{Ti}(\theta_j) = P_\mathrm{t}G_{\max,i}\left(\alpha_{Ti}\cos^{2t}(\theta_j)+\beta_{Ti}\cos^{t}(\theta_j)+\gamma_{Ti}\right) +n_{s,i},\,i=1,2,3; \,\,\,\,\,\,\,\,\,\,\,\,\,\,\,\mathrm{for~the~TPM}
		\end{equation}
		\begin{equation}\label{II-0.6b}
			\hat{s}_{i,j}(\theta_j)=P_\mathrm{t}G_{\max,i}G_{Ei}(\theta_j) = P_\mathrm{t}G_{\max,i}\left(\alpha_{Ei}\cdotp \mathrm{exp}(2k\theta_j)+\beta_{Ei}\cdotp \mathrm{exp}(k\theta_j)+\gamma_{Ei}\right)+n_{s,i},\,i=1,2,3;  \,\,\,\,\mathrm{for~the~EPM}
		\end{equation}
	\end{subequations}
	\vspace{-25 pt}
	{\noindent} \rule[1pt]{18cm}{0.1em}\\
\end{figure*}

\section{AOA Estimation Algorithm Based on the Generalized Lambertian Radiation Models}\label{III}
\subsection{The Two Proposed AOA Estimation Algorithms}
Equation \eqref{II-0.6a} and \eqref{II-0.6b} reveal that the radiation angles can be well estimated by the received photocurrents as long as $G(\theta)$ can be well characterized. Therefore, we use the photocurrent ratio to estimate $\hat{\theta}_j$ and the ratio can be expressed as 
\begin{equation}\label{III-0.1}
	\hat{r}_{pq}=\frac{\hat{s}_{p,j}}{\hat{s}_{q,j}}=\frac{s_{p,j}+n_{s,p}}{s_{q,j}+n_{s,q}}.
\end{equation}
We use $o,p,q\in \{1, 2, 3\}$ to denote the indexes $i$ of the type of LEDs. $\hat{s}_{p,j}, \hat{s}_{q,j}$ are the received photocurrents for the $p$th and $q$th types of lenses in the $j$th LED array. $n_{s,p},n_{s,q}$ are the Gaussian noise received from different types of lenses. When the noise level is sufficiently low, we have $P_t G_{{\max},i}G_i(\theta) \gg n_{s,i}$ and $\hat{r}_{pq}$ in \eqref{III-0.1} can be approximated by the Taylor series expansion at $n_{s,p}=n_{s,q}=0$ as
\begin{equation}\label{III-0.2}
	\begin{split}
			\hat{r}_{pq}
			=&\frac{P_\mathrm{t}G_{\max,p} {G}_p(\theta_j) +n_{s,p}}{P_\mathrm{t}G_{\max,q} {G}_q(\theta_j) +n_{s,q}}\\
			=&\frac{G_{\max,p} {G}_p(\theta_j)}{G_{\max,q} {G}_q(\theta_j)} + o(n_{s,p})+o(n_{s,q})\\
			&+\frac{\partial \left( \left(  G_{\max,p} {G}_p(\theta_j)  \right)    /\left( G_{\max,q} {G}_q(\theta_j)\right) \right)    }
			{\partial \left( G_{\max,p} {G}_p(\theta_j) \right)} n_{s,p}\\ 
			&+\frac{\partial  \left(  \left(G_{\max,p} {G}_p(\theta_j)\right)/\left(G_{\max,q} {G}_q(\theta_j)\right) \right)   }{\partial \left( G_{\max,q} {G}_q(\theta_j) \right)} n_{s,q} \\
			=&\underbrace{\frac{G_{\max,p}{G}_p(\theta_j)}{G_{\max,q}{G}_q(\theta_j)}}_{r_{pq}} +o(n_{s,p})+o(n_{s,q}) \\
			&+\underbrace{\frac{1}{P_\mathrm{t}G_{\max,q} {G}_q(\theta_j)}n_{s,p}-\frac{G_{\max,p}{G}_p(\theta_j)}{P_\mathrm{t}G_{\max,q}^2 {G}_q^2(\theta_j)}n_{s,q}}_{n_{r,pq}} \\
	\end{split}
\end{equation}
where $o(\cdot)$ denotes the higher-order infinitesimal quantity; $r_{pq}$ is the ratio of received photocurrents without noise; $P_t$ is unknown and we take the photocurrent ratios to cancel $P_t$, which can be time-varying and unpredictable. Since $n_{s,p}$ and $n_{s,q}$ follow independent zero-mean Gaussian distributions with unequal variances, $n_{r,pq}\sim\mathcal{N}(0,\sigma^2_{r,pq})$ is the additive Gaussian noise imposed on $r_{pq}$ where 
\begin{equation}\label{III-0.3}
	\sigma^2_{r,pq}=\frac{G_{\max,p}^2{G}^2_p(\theta_j)}{P^2_\mathrm{t}G_{\max,q}^4{G}_q^4(\theta_j)}\sigma^2_{s,q}+\frac{1}{P^2_\mathrm{t}G_{\max,q}^2{G}_q^2(\theta_j)}\sigma^2_{s,p}.
\end{equation}
According to \eqref{III-0.2} and \eqref{III-0.3}, the conditional probability density function (PDF) of $\hat{r}_{pq}$ can be expressed as
\begin{equation}\label{III-0.4}
	\begin{split}
		&f(\hat{r}_{pq};r_{pq},\sigma_{r,pq}) \\ &=\frac{1}{\sqrt{2\pi}\sigma_{r,pq}}\mathrm{exp}\left(-\frac{\left(\hat{r}_{pq}-r_{pq}\right)^2}{2\sigma^2_{r,pq}}\right) \\
		&=\frac{1}{\sqrt{2\pi}\sigma_{r,pq}}\mathrm{exp}\left(-\frac{\left(\hat{r}_{pq}- \frac{G_{\max,p}{G}_p(\theta_j)}{G_{\max,q}{G}_q(\theta_j)}\right)^2}{2\sigma^2_{r,pq}}\right).    \\ 
	\end{split}
\end{equation}
Based on the PDF of $\hat{r}_{pq}$ in \eqref{III-0.4}, we build the relationship between the LED radiation pattern model $G_i(\theta_j)$ and the radiation angle $\theta_j$, and thus we use the TPM or the EPM to estimate $\theta_j$.

For example, we substitute \eqref{II-0.6a} into \eqref{III-0.4} and the PDF can be obtained as 
\begin{equation}\label{III-0.5}
	\begin{split}
		&f_T(\hat{r}_{pq};r_{pq},\sigma_{r,pq}) 
		=\frac{1}{\sqrt{2\pi}\sigma_{r,pq}} \\
		&\cdotp \mathrm{exp}  \left(-\frac{\left(\hat{r}_{pq}- \frac{G_{\max,p}}{G_{\max,q}} \frac{\alpha_{Tp} \cos^{2t}(\theta_j)+\beta_{Tp} \cos^{t}(\theta_j) +\gamma_{Tp}}{\alpha_{Tq} \cos^{2t}(\theta_j) +\beta_{Tq} \cos^{t}(\theta_j) +\gamma_{Tq}}\right)^2}{2\sigma^2_{r,pq}}\right),\\ 
	\end{split}
\end{equation}
which can be used to estimate the angle $\theta_j$ by the nonlinear least-squares (LS) estimator under the constant variance approximation of $\sigma^2_{r,pq}$. 
We define $u_{pq}:= \cos^t(\theta_j)$ and $u_{pq}$ is obtained by solving the following LS problem
\begin{equation}\label{III-0.6}
	\begin{split}
		\hat{u}_{pq}&=\arg\mathop{\max}\limits_{\cos^t(\theta_j)}f_T(\hat{r}_{pq};r_{pq},\sigma_{r,pq})  \\ 
		&=\arg \mathop{\max} \limits_{\cos^t(\theta_j)} \ln \left(f_T(\hat{r}_{pq};r_{pq},\sigma_{r,pq})\right)  \\ 
		&= 
		\arg\mathop{\min}\limits_{u_{pq}} 
		\underbrace{\left(\hat{r}_{pq}-  \frac{G_{\max,p}(\alpha_{Tp} u_{pq}^2+\beta_{Tp} u_{pq}+\gamma_{Tp})}{G_{\max,q}(\alpha_{Tq} u_{pq}^2+\beta_{Tq} u_{pq}+\gamma_{Tq})}\right)^2}_{g(u_{pq})}.
	\end{split}
\end{equation}
Taking the derivative of the objective function of $g(u_{pq})$ and setting it to zero, we obtain the two possible minimizers of \eqref{III-0.6} as 
\begin{equation}\label{III-0.7}
	\hat{u}_{pq}(\hat{r}_{pq})=	\left\{ \begin{array}{l}
		\hat{u}_{pq-}(\hat{r}_{pq})= \frac{\lambda_1-\sqrt{\lambda_2}}{\lambda_3}\\
		\hat{u}_{pq+}(\hat{r}_{pq})=\frac{\lambda_1+\sqrt{\lambda_2}}{\lambda_3}	\end{array}\right.
\end{equation}
respectively, where
\begin{equation}\label{III-0.8}
	\begin{split}
		\lambda_1&=G_{\max,p}\beta_{Tp}-G_{\max,q}\beta_{Tq}\hat{r}_{pq}; \\  \lambda_2&=(G_{\max,p}\beta_{Tp}-G_{\max,q}\beta_{Tq}\hat{r}_{pq})^2 \\ 
		&- 4(G_{\max,q}\alpha_{Tq}\hat{r}_{pq}-G_{\max,p}\alpha_{Tp}) \\
		&\cdot(   G_{\max,q}\gamma_{Tq}\hat{r}_{pq}-G_{\max,p}\gamma_{Tp});\\ \lambda_3&=2(G_{\max,q}\alpha_{Tq}\hat{r}_{pq}-G_{\max,p}\alpha_{Tp}).
	\end{split}
\end{equation}
Based on the estimation of $\hat{u}_{pq}$ in \eqref{III-0.7}, the $j$th radiation angle estimated with the $p$th and the $q$th types of LED (denoted by $\hat{\theta}_{j,pq}$) has at most two solutions in terms of the TPM as
\begin{equation}\label{III-0.9}
	\hat{\mathrm{\theta}}_{\mathrm{T}j,pq}=
		\left\{ \begin{array}{l}
		\hat{\theta}_{\mathrm{T}j,pq-}={\mathrm{arc}\cos \sqrt[t]{\hat{u}_{pq-}(\hat{r}_{pq})}} \\
		\hat{\theta}_{\mathrm{T}j,pq+}={\mathrm{arc}\cos \sqrt[t]{\hat{u}_{pq+}(\hat{r}_{pq})}}
	\end{array}\right.
\end{equation}
in the region $\theta_j \in [0,\pi/2]$.

To obtain the radiation angle estimation of $\theta_j$ with the EPM in \eqref{II-0.5}, we follow the same process from \eqref{III-0.5} to \eqref{III-0.9}, and get
\begin{equation}\label{III-0.10}
	\hat{\mathrm{\theta}}_{\mathrm{E}j,pq}=
	\left\{ \begin{array}{l}
		\hat{\theta}_{\mathrm{E}j,pq-}={\frac{\ln\hat{v}_{pq-}(\hat{r}_{pq})}{k}} \\
		\hat{\theta}_{\mathrm{E}j,pq+}={\frac{\ln\hat{v}_{pq+}(\hat{r}_{pq})}{k}}
	\end{array}\right.
\end{equation}
where $v:= \mathrm{exp}(k\theta_j)$ in the region $\theta_j \in [0,\pi/2]$. The detailed derivations of \eqref{III-0.10} are shown in Appendix \ref{a-1}.
\subsection{Elimination of the False AOA Solutions}
 \begin{algorithm}[t]
	\caption{AOA Estimation Based on the Generalized Lambertian Models}
	\label{AOA}
	\SetAlgoLined
	\KwData{incident light photocurrents with noise $\hat{s}_{i,j}$, the maximum concentrator photocurrent gain $G_{\max,i}$}
	\KwResult{estimated radiation angle $\hat{\theta}_j$}
	initialize maximum photocurrent gain $G_{\max,i}$; calculate $\hat{r}_{pq}$ and $\hat{r}_{po}$ using $\hat{s}_{p,j},\hat{s}_{q,j},\hat{s}_{o,j}$\; 
	
	\While{using the TPM model}{
		obtain $G_{Ti}(\theta_j)$ with fitting parameters $\alpha_{Ti},~\beta_{Ti},~\gamma_{Ti},~t>0$ in \eqref{II-0.4}\;
		solve \eqref{III-0.7} to obtain $\hat{\mathrm{\theta}}_{\mathrm{T}j,pq}$ in \eqref{III-0.9}\;
		
		substitute $\hat{r}_{po}$ with $\hat{r}_{pq}$ in \eqref{III-0.5} and repeat similar process of $\hat{r}_{pq}$ to obtain $\hat{\mathrm{\theta}}_{\mathrm{T}j,po}$ in \eqref{III-0.11}\;
		obtain $\hat{\theta}_{j}=\hat{\theta}_{\mathrm{T}j}$ from $\hat{\mathrm{\theta}}_{\mathrm{T},pq}$ and  $\hat{\mathrm{\theta}}_{\mathrm{T},po}$ by \eqref{III-0.12};
	}
	\While{using the EPM model}{
		obtain $G_{Ei}(\theta_j)$ with fitting parameters $\alpha_{Ei},~\beta_{Ei},~\gamma_{Ei},~k$ in \eqref{II-0.5}\;
		calculate $\hat{\mathrm{\theta}}_{\mathrm{E}j,pq}$ in \eqref{III-0.10}\;
		
		obtain $\hat{r}_{po}$ and repeat similar process of $\hat{r}_{pq}$ to obtain $\hat{\mathrm{\theta}}_{\mathrm{E}j,po}$ in \eqref{III-0.14}\;
		obtain $\hat{\theta}_{j}=\hat{\theta}_{\mathrm{E}j}$ from $\hat{\mathrm{\theta}}_{\mathrm{E},pq}$ and  $\hat{\mathrm{\theta}}_{\mathrm{E},po}$ by \eqref{III-0.15};
	}

	\KwOut{$\hat{\theta}_j=\hat{\theta}_{\mathrm{T}j}$ in the TPM; $\hat{\theta}_j=\hat{\theta}_{\mathrm{E}j}$ in the EPM; } 
	
\end{algorithm}
Since the AOA estimation for $\theta_j$ only has one true solution, eqs. \eqref{III-0.9} and \eqref{III-0.10} both have one fake solution to eliminate.
We employ the $o$th type of LED and calculate the photocurrent ratio $\hat{r}_{po}={\hat{s}_{p,j}}/{\hat{s}_{o,j}}$ to select the true solution. Following the same processes from \eqref{III-0.5} to \eqref{III-0.9}, the additional solution sets based on the TPM and the EPM are obtained as  
\begin{equation}\label{III-0.11}
	\hat{\mathrm{\theta}}_{\mathrm{T}j,po}=
	\left\{ \begin{array}{l}
		\hat{\theta}_{\mathrm{T}j,po-}={\mathrm{arc}\cos \sqrt[t]{\hat{u}_{po-}(\hat{r}_{pq})}} \\
		\hat{\theta}_{\mathrm{T}j,po+}={\mathrm{arc}\cos \sqrt[t]{\hat{u}_{po+}(\hat{r}_{pq})}}
	\end{array}\right.
\end{equation}
and 
\begin{equation}\label{III-0.14}
	\hat{\mathrm{\theta}}_{\mathrm{E}j,po}=
	\left\{ \begin{array}{l}
		\hat{\theta}_{\mathrm{E}j,po-}={\frac{\ln\hat{v}_{po-}(\hat{r}_{pq})}{k}} \\
		\hat{\theta}_{\mathrm{E}j,po+}={\frac{\ln\hat{v}_{po+}(\hat{r}_{pq})}{k}}
	\end{array}\right.
\end{equation}
where $\hat{u}_{po-}$ , $\hat{u}_{po+}$ and  $\hat{v}_{po-}$ , $\hat{v}_{po+}$ are calculated by $\hat{r}_{po}$ of the TPM and the EPM respectively.
Each solution set in \eqref{III-0.9}, \eqref{III-0.10}, \eqref{III-0.11} and \eqref{III-0.14} contains only one solution close to the real radiation angle $\theta_j$, and we identify the final estimation of $\hat{\theta}_{\mathrm{T}j}$ and $\hat{\theta}_{\mathrm{E}j}$ by comparing and finding the closest two estimated angles with
\begin{equation}\label{III-0.12}
	\hat{\theta}_{\mathrm{T}j}=\left\{\begin{array}{l}
		\hat{\theta}_{\mathrm{T}j,pq+},  d_{\mathrm{T}j,po}\left(\hat{\theta}_{\mathrm{T}j,pq+}\right) \,\textless\,\, d_{\mathrm{T}j,po}\left(\hat{\theta}_{\mathrm{T}j,pq-}\right) \\
		\hat{\theta}_{\mathrm{T}j,pq-},  d_{\mathrm{T}j,po}\left(\hat{\theta}_{\mathrm{T}j,pq+}\right)  \geq \, d_{\mathrm{T}j,po}\left(\hat{\theta}_{\mathrm{T}j,pq-}\right)
	\end{array}\right.,
\end{equation} 
\begin{equation}\label{III-0.15}
	\hat{\theta}_{\mathrm{E}j}=\left\{\begin{array}{l}
		\hat{\theta}_{\mathrm{E}j,pq+}, \, d_{\mathrm{E}j,po}\left(\hat{\theta}_{\mathrm{E}j,pq+}\right) \,\textless\,\, d_{\mathrm{E}j,po}\left(\hat{\theta}_{\mathrm{E}j,pq-}\right) \\
		\hat{\theta}_{\mathrm{E}j,pq-}, \, d_{\mathrm{E}j,po}\left(\hat{\theta}_{\mathrm{E}j,pq+}\right)  \geq \, d_{\mathrm{E}j,po}\left(\hat{\theta}_{\mathrm{E}j,pq-}\right)
	\end{array}\right.
\end{equation} 
where $d_{\mathrm{T}j,po}\left(\hat{\theta}_{\mathrm{T}j,pq+}\right)$  and $d_{\mathrm{E}j,po}\left(\hat{\theta}_{\mathrm{E}j,pq+}\right)$ are the distance calculated by the TPM and the EPM with the method in \cite[eq. 18]{huang2025Angle}, which means the minimum distance from $\hat{\theta}_{\mathrm{T}j,pq+}$ to $\hat{\theta}_{\mathrm{T}j,po}$ and $d_{j,po}\left(\hat{\theta}_{j,pq+}\right)$ can be defined as
\begin{equation}\label{III-0.13}
	\begin{split}
		d_{j,po}(\hat{\theta}_{j,pq+}):=\min  \left\{  \vert \hat{\theta}_{j,pq+}-\hat{\theta}_{j,po+} \vert , 
		\vert  \hat{\theta}_{j,pq+}-\hat{\theta}_{j,po-}\vert \right\}
	\end{split}
\end{equation}   
which means that the real radiation angle $\hat{\theta}_{\mathrm{T}j}$ or $\hat{\theta}_{\mathrm{E}j}$ are supposed to be the shared solution within the solutions of $\hat{\theta}_{\mathrm{T},pq}$, $\hat{\theta}_{\mathrm{T},po}$ or $\hat{\theta}_{\mathrm{E},pq}$, $\hat{\theta}_{\mathrm{E},po}$ respectively. 

Therefore, the two proposed LED radiation models, TPM and EPM, are used to estimate the radiation angle $\theta_j$. Due to the horizontally placed PDs in the receiver, we obtain $\theta_j=\phi_j$. The coordinates of the receiver can be estimated based on the AOA estimation results.
Algorithm \ref{AOA} proposes novel AOA estimation algorithms calculated by the TPM and EPM for triple-lens LED arrays, which are based on the LS estimation in the high signal-to-noise ratio (SNR) regime.

\section{3D Positioning Based on the AOA Estimation}\label{IV}

\begin{figure}[t]
	\centering
	\includegraphics[scale=0.56]{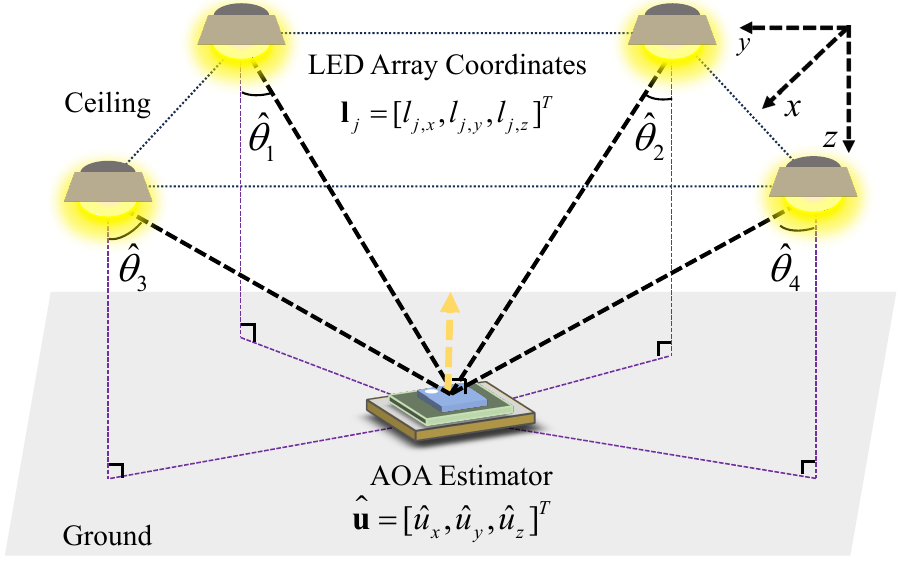}
	\caption{The positioning algorithm based on the AOA estimation.}
	\label{Positioning}
	\vspace{-10 pt}
\end{figure}

In Section \ref{III}, we proposed new AOA estimation algorithms with the generalized LED radiation models. Based on the AOA estimation of $\theta_j$, the 3D indoor positioning algorithms can be obtained in this section.
Fig. \ref{Positioning} shows the positioning scheme composed of four LED arrays and an AOA estimator. $\hat{\theta}_1,\hat{\theta}_2,\hat{\theta}_3,\hat{\theta}_4$ are obtained by the four LED arrays where the four LED arrays are set at the same height with $l_{j,z}=l_z=0$ m. The AOA estimator is composed of only one PD. The relationship among the LED coordinates $\mathbf{l}_j$, the AOA estimation results $\hat{\theta}_j$s and the estimated receiver coordinates $\hat{\mathbf{u}}$ are expressed as
\begin{equation}\label{IV-0.1}
	\hat{u}_z^2 \tan^2\hat{\theta}_j= (l_{j,x}-\hat{u}_x)^2 +(l_{j,y}-\hat{u}_y)^2
\end{equation}
and we substitute $j=1,2,3,4$ into \eqref{IV-0.1} to obtain the following equation set as
\begin{equation}\label{IV-0.7}
	\left\{ \begin{array}{l}
		\hat{u}_z^2 \tan^2\hat{\theta}_1= (l_{1,x}-\hat{u}_x)^2 +(l_{1,y}-\hat{u}_y)^2 \\
		\hat{u}_z^2 \tan^2\hat{\theta}_2= (l_{2,x}-\hat{u}_x)^2 +(l_{2,y}-\hat{u}_y)^2 \\
		\hat{u}_z^2 \tan^2\hat{\theta}_3= (l_{3,x}-\hat{u}_x)^2 +(l_{3,y}-\hat{u}_y)^2 \\
		\hat{u}_z^2 \tan^2\hat{\theta}_4= (l_{4,x}-\hat{u}_x)^2 +(l_{4,y}-\hat{u}_y)^2 \\
	\end{array}\right..
\end{equation}
Subtracting equation set \eqref{IV-0.7} in pairs, we obtain three linear equations that can be expressed in matrix form as
\begin{equation}\label{IV-0.9}
	\begin{split}
		&\underbrace{\begin{bmatrix}
			2(l_{2,x}-l_{1,x})&2(l_{2,y}-l_{1,y})& \tan^2\hat{\theta}_2-\tan^2\hat{\theta}_1\\
			2(l_{3,x}-l_{1,x})&2(l_{3,y}-l_{1,y})& \tan^2\hat{\theta}_3-\tan^2\hat{\theta}_1\\
			2(l_{4,x}-l_{1,x})&2(l_{4,y}-l_{1,y})& \tan^2\hat{\theta}_4-\tan^2\hat{\theta}_1
		\end{bmatrix}}_{\hat{\mathbf{\Psi}}}
		 \\
		&\cdot \underbrace{\begin{bmatrix}
			\hat{u}_x\\
			\hat{u}_y\\
			\hat{u}_z^2
		\end{bmatrix}}_{\hat{\mathbf{u}}'}
	=\underbrace{\begin{bmatrix}
			l_{2,x}^2-l_{1,x}^2+l_{2,y}^2-l_{1,y}^2\\
			l_{3,x}^2-l_{1,x}^2+l_{3,y}^2-l_{1,y}^2\\
			l_{4,x}^2-l_{1,x}^2+l_{4,y}^2-l_{1,y}^2
		\end{bmatrix}}_{\mathbf{d}}. \\
	\end{split}
\end{equation}
where $\hat{\mathbf{\Psi}}$ is the parameter matrix for $\hat{\mathbf{u}}'=[\hat{u}_x,\hat{u}_y,
\hat{u}_z^2]^T$ and $\hat{\mathbf{u}}'$ can be solved as
\begin{equation}\label{IV-0.11}
	\hat{\mathbf{u}}'=\hat{\mathbf{\Psi}}^{-1}\mathbf{d} 
\end{equation}
and the estimated receiver position $\hat{\mathbf{u}}$ can be obtained by removing the square operation on $\hat{u}_z$ in $\hat{\mathbf{u}}'=[\hat{u}_x,\hat{u}_y,\hat{u}_z^2]^T$ in \eqref{IV-0.9} as
\begin{equation}\label{IV-0.68}
	\hat{\mathbf{u}}=\left[\hat{u}_x,\hat{u}_y, \sqrt{[\hat{\mathbf{\Psi}}^{-1}\mathbf{d}]_3} \right]^T
\end{equation}
where $[\cdot]_3$ denotes the third element of the vector.

Equations \eqref{IV-0.9}$-$\eqref{IV-0.68} describe the relationship among estimated angle $\hat{\theta}_j$, LED arrays coordinates $\mathbf{l}_j$ and estimated receiver position $\hat{\mathbf{u}}$. 
The existence and uniqueness of $\hat{\mathbf{u}}$ are related to the determinant of $\hat{\mathbf{\Psi}}$ and it can be expressed as 
\begin{equation}\label{IV-0.10}
	\begin{split}
		\det(\hat{\mathbf{\Psi}}) 
		&=2(l_{2,x}\!-\!l_{1,x})\!
		\begin{vmatrix}
			2(l_{3,y}\!-\!l_{1,y})\!
			&\tan^2\!\hat{\theta}_3\!-\!\tan^2\!\hat{\theta}_1\\
			2(l_{4,y}\!-\!l_{1,y})\!
			&\tan^2\!\hat{\theta}_4\!-\!\tan^2\!\hat{\theta}_1
		\end{vmatrix}\\
		&-2(l_{3,x}\!-\!l_{1,x})\!
		\begin{vmatrix}
			2(l_{2,y}\!-\!l_{1,y})\!
			&\tan^2\!\hat{\theta}_2\!-\!\tan^2\!\hat{\theta}_1\\
			2(l_{4,y}\!-\!l_{1,y})\!
			&\tan^2\!\hat{\theta}_4\!-\!\tan^2\!\hat{\theta}_1
		\end{vmatrix}\\
		&+2(l_{4,x}\!-\!l_{1,x})\!
		\begin{vmatrix}
			2(l_{2,y}\!-\!l_{1,y})\!
			&\tan^2\!\hat{\theta}_2\!-\!\tan^2\!\hat{\theta}_1\\
			2(l_{3,y}\!-\!l_{1,y})\!
			&\tan^2\!\hat{\theta}_3\!-\!\tan^2\!\hat{\theta}_1
		\end{vmatrix}\\
	\end{split}
\end{equation}
For cases whether $\det(\hat{\mathbf{\Psi}})$ equals 0, the solution of $\hat{\mathbf{u}}$ is as follows.
\subsubsection{$\det(\hat{\mathbf{\Psi}})=0$}
There are three conditions that lead to $\det(\hat{\mathbf{\Psi}})=0$. First, $l_{1,x}=l_{2,x}=l_{3,x}=l_{4,x}$, which means the four LED arrays are placed parallel to the $y$-axis. Second, we obtain $l_{1,y}=l_{2,y}=l_{3,y}=l_{4,y}$, which means the four LED arrays are placed parallel to the $x$-axis. Third, $\tan^2\hat{\theta}_1=\tan^2\hat{\theta}_2=\tan^2\hat{\theta}_3=\tan^2\hat{\theta}_4$, which means four LED arrays are distributed on a circle centered around the projection of the receiver onto the light plane. Under these mentioned conditions, there are infinitely many or zero solutions of $\hat{\mathbf{u}}'$, and thus the case should be avoided when installing the LED arrays.

\subsubsection{$\det(\hat{\mathbf{\Psi}})\neq0$}
Since $\hat{\mathbf{\Psi}}$ is a non-singular matrix, the solution of estimated receiver position $\hat{\mathbf{u}}$ is shown in \eqref{IV-0.68}.

Algorithm \ref{3D} summarizes the positioning algorithm steps from $\hat{\theta}_j$ to $\hat{\mathbf{u}}$. The AOA results is calculated by the two proposed models in \eqref{III-0.12} and \eqref{III-0.15} and the estimated coordinates of the receiver are calculated by the estimated AOA results.

\begin{algorithm}[t]
\caption{Positioning Algorithms Based on the AOA Estimation}
\label{3D}
\SetAlgoLined
\KwData{The estimated radiation angles $\hat{\theta}_j$s calculated by \eqref{III-0.12} and \eqref{III-0.15}, LED coordinates $\mathbf{l}_j$s.}
\KwResult{Estimated receiver coordinate $\hat{\mathbf{u}}$.}
calculate $\hat{\mathbf{\Psi}}$ and $\mathbf{d}$ in \eqref{IV-0.9} with $\hat{\theta}_j$s and $\mathbf{l}_j$s\;
\eIf{$\det(\hat{\Psi}) = 0$}{
	no solution exists ($\hat{\mathbf{\Psi}}$ is a singular matrix)\;
}{
	calculate the unique solution $\hat{\mathbf{u}}' = \hat{\Psi}^{-1}\hat{\mathbf{d}}$\;
}
obtain $\hat{\mathbf{u}}$ in \eqref{IV-0.68}\;

\KwOut{$\hat{\mathbf{u}}$\;}

\end{algorithm}
\section{Errors Analysis of AOA Estimation and Positioning}\label{V}

Based on the AOA estimation results, the receiver coordinates are determined by algorithm \ref{3D}. However, the positioning precision is sensitive to AOA estimation errors. To quantify these impacts, error analyses are conducted to evaluate the accuracy of the AOA and VLP algorithms.

\subsection{Errors Analysis of the AOA Estimation Algorithm \ref{AOA}}\label{V-A}
To verify the accuracy of the two proposed schemes, we perform error analysis for the two AOA estimation results of \eqref{III-0.12} and \eqref{III-0.15}.
Since the two proposed schemes follow a similar procedure for error analysis, we select the TPM result in \eqref{III-0.12} as an example. For the two solutions in \eqref{III-0.12}, we discuss the AOA results in two cases as follows.
\subsubsection{$\hat{\theta}_{\mathrm{T}j}=\hat{\theta}_{\mathrm{T}j,pq+}$}
We assume $\hat{\theta}_{\mathrm{T}j,pq+}$ in \eqref{III-0.9} as the AOA result and it can be expressed by taking the Taylor series expansion at $u_{pq+}({r}_{pq})$ in \eqref{III-0.9} as
\begin{equation}\label{V-0.2}	
	\begin{split}
	&\hat{\theta}_{\mathrm{T}j,pq+}={\mathrm{arc}\cos \sqrt[t]{\hat{u}_{pq+}(\hat{r}_{pq})}}\\
	=&\underbrace{{\mathrm{arc}\cos \sqrt[t]{{u}_{pq+}({r}_{pq})}}}_{\theta_{\mathrm{T}j,pq+}}+\underbrace{\frac{\partial \left(\mathrm{arc}\cos \sqrt[t]{{u}_{pq+}({r}_{pq})}\right)}{\partial r_{pq}}n_{r,pq}}_{\Delta \theta_{\mathrm{T}j,pq+}} \\
	&+o(n_{r,pq})	
	\end{split}
\end{equation}
where $\Delta \theta_{\mathrm{T}j,pq+}$ describes the error of TPM-based AOA estimation; $\hat{u}_{pq+}(\hat{r}_{pq})$ has been calculated by substituting \eqref{III-0.8} into \eqref{III-0.7}; the noise $n_{r,pq}$ has been obtained in \eqref{III-0.2}.
Since $o(n_{r,pq})$ is much less than the other items in \eqref{V-0.2}, it is negligible, and the estimated error $\Delta \theta_{\mathrm{T}j,pq+}$ can be obtained as 
\begin{equation}\label{V-0.6}
	\begin{split}
		&\Delta \theta_{\mathrm{T}j,pq+}=\hat{\theta}_{\mathrm{T}j,pq+}-{\theta}_{\mathrm{T}j,pq+}\\
		&= \frac{\partial}{\partial {r}_{pq}}\left({\mathrm{arc}\cos\sqrt[t]{{{u}}_{pq+}(r_{pq})}}\right)n_{r,pq}	  \\
		&=\dfrac{G_{\max,q}}{t}\cdot {\underbrace{\left( \frac{\lambda_{1} + \sqrt{\lambda_2}}{\lambda_3} \right)}_{\lambda_+}}^{\frac{(1-t)}{t}}\\
			\cdot &\dfrac{  \left( \alpha_{Tq} \left( \dfrac{\lambda_1 + \sqrt{\lambda_2}}{\lambda_3} \right)^2 + \beta_{Tq} \dfrac{\lambda_1 + \sqrt{\lambda_2}}{\lambda_3} + \gamma_{Tq} \right) }{ \sqrt{1 - \left( \dfrac{\lambda_1 + \sqrt{\lambda_2}}{\lambda_3} \right)^{2/t}} \cdot \left( \sqrt{\lambda_2} \right) } n_{r,pq} \\
		&=\underbrace{\dfrac{G_{\max,q}}{t} \cdot \lambda_+^{\frac{(1-t)}{t}}  \cdot \frac{\alpha_{Tq}\lambda_+^2+\beta_{Tq} \lambda_++\gamma_{Tq} }{ \sqrt{\lambda_2} \cdot\sqrt{1-\lambda_+^{2/t}}}}_{C_{\mathrm{T}j,pq+}}n_{r,pq}\\
 	\end{split}
\end{equation}
where $\lambda_+= \frac{\lambda_{1}+\sqrt{\lambda_2}}{\lambda_3} $; $C_{\mathrm{T}j,pq-}$; $C_{\mathrm{T}j,pq+}$ is the coefficient of $n_{r,pq}$ in $\Delta \theta_{\mathrm{T}j,pq+}$. 
\subsubsection{$\hat{\theta}_{\mathrm{T}j}=\hat{\theta}_{\mathrm{T}j,pq-}$}
Similarly, we assume $\hat{\theta}_{\mathrm{T}j,pq-}$ in \eqref{III-0.9} as the final AOA result and repeat the process of \eqref{V-0.2} and \eqref{V-0.6}, the estimated result $\hat{\theta}_{\mathrm{T}j,pq-}$ can be obtained as  
\begin{equation}\label{V-0.11}	
	\begin{split}
		&\hat{\theta}_{\mathrm{T}j,pq-}
		=\theta_{\mathrm{T}j,pq-}+\Delta \theta_{\mathrm{T}j,pq-} \\
		&=\theta_{\mathrm{T}j,pq-}+\underbrace{\dfrac{G_{\max,q}}{t}  \lambda_-^{\frac{(1-t)}{t}}   \frac{\alpha_{Tq}\lambda_-^2+\beta_{Tq} \lambda_-+\gamma_{Tq} }{ \sqrt{\lambda_2} \cdot\sqrt{1-\lambda_-^{2/t}}}}_{C_{\mathrm{T}j,pq-}}n_{r,pq} \\
	\end{split}
\end{equation}
where $\lambda_-= \frac{\lambda_{1}-\sqrt{\lambda_2}}{\lambda_3} $; $C_{\mathrm{T}j,pq-}$ is the coefficient of $n_{r,pq}$.

After the discussion of the two cases, the selection operation in \eqref{III-0.12} determines the final angular estimate $\hat{\theta}_{\mathrm{T}j}$ and its estimated error $\Delta \theta_{\mathrm{T}j}$ from the candidate pairs in \eqref{V-0.2} and \eqref{V-0.11}. The final estimated angle can be obtained as
\begin{equation}\label{V-0.10}
	\hat{\theta}_{\mathrm{T}j}=\theta_{\mathrm{T}j}+\underbrace{C_{\mathrm{T}j,pq} \cdot n_{r,pq}}_{\Delta \theta_{\mathrm{T}j}} 
\end{equation}
where $n_{r,pq}\sim\mathcal{N}(0,\sigma^2_{r,pq})$ has been obtained in \eqref{III-0.2}; $C_{\mathrm{T}j,pq}$ is the noise scale factor after the selection between \eqref{V-0.6} and \eqref{V-0.11}, and we obtain $\Delta \theta_{\mathrm{T}j}\sim\mathcal{N}(0,C_{\mathrm{T}j,pq}^2 \cdotp \sigma^2_{r,pq}) $.
We substitute $j=1,2,3,4$ into \eqref{V-0.10} to obtain 
 \begin{equation}\label{IV-0.27}
	\hat{\boldsymbol{\theta}}_T =\boldsymbol{\theta}_T +\Delta \boldsymbol{\theta}_T
\end{equation}
where $\hat{\boldsymbol{\theta}}_T=[\hat{\theta}_{T1},\hat{\theta}_{T2},\hat{\theta}_{T3},\hat{\theta}_{T4}]^T$ is the estimated AOA vector; $\Delta \boldsymbol{\theta}_T=[\Delta \theta_{T1},\Delta \theta_{T2},\Delta \theta_{T3},\Delta \theta_{T4}]^T$ is the estimated error vector and the covariance matrix can be obtained as
\begin{equation}\label{IV-0.46}
	\begin{split}
		\mathbf{\Sigma}_{\Delta \boldsymbol{\theta}_T}=&\mathrm{diag}(\sigma^2_{\Delta\theta_{T1}},\sigma^2_{\Delta\theta_{T2}},\sigma^2_{\Delta\theta_{T3}},\sigma^2_{\Delta\theta_{T4}})\\
		=&\sigma^2_{r,pq}\mathrm{diag}(C_{\mathrm{T}1,pq}^2,C_{\mathrm{T}2,pq}^2,C_{\mathrm{T}3,pq}^2,C_{\mathrm{T}4,pq}^2)
	\end{split}
\end{equation}
and 
\begin{figure*}[t]
	\centering
	\begin{equation}\label{IV-0.34}
		\Delta \theta_{Tj}=
		\frac{\dfrac{G_{\max,q}}{t} \cdot \lambda_+^{\frac{(1-t)}{t}}  \cdot \frac{\alpha_{Tq}\lambda_+^2+\beta_{Tq} \lambda_++\gamma_{Tq} }{\sqrt{1-\lambda_+^{2/t}}}}{((G_{\max,p}\beta_{Tp}-G_{\max,q}\beta_{Tq}r_{pq})^2-4(G_{\max,q}\alpha_{Tq}r_{pq}-G_{\max,p}\alpha_{Tp}) 
			(G_{\max,q}\gamma_{Tq}r_{pq}-G_{\max,p}\gamma_{Tp}))^{\frac{1}{2}}} \cdot n_{r,pq}.
	\end{equation}
		\vspace{-55 pt}
    {\noindent} \rule[-40 pt]{18cm}{0.1em}
\end{figure*}
the AOA estimation error $\Delta \theta_{Tj}$ is detailed in \eqref{IV-0.34}.
As shown in \eqref{IV-0.34}, the denominator approaching zero drives the estimation error to infinity. Specifically, nearly identical parameters of $G_{\max}, \alpha_T, \beta_T, \gamma_T$ and $r_{pq} \approx 1$ cause the denominator to approach zero. Therefore, selecting LEDs with distinct parameters can reduce the error of the AOA estimation.
Besides, if the transmission power $P_t$ increases, the parameter $C_{\mathrm{T}j,pq}$ remains unaffected because $P_t$ is canceled in the ratio. However, as shown in \eqref{III-0.3}, the noise variance of $n_{r,pq}$ decreases with higher $P_t$. This effectively improves the AOA estimation accuracy, which aligns with common intuition.

Equations \eqref{V-0.2}$-$\eqref{V-0.11} establish the mapping between Gaussian noise and TPM-based AOA estimation errors, and the covariance matrix $\mathbf{\Sigma}_{\Delta \boldsymbol{\theta}_T}$ in \eqref{IV-0.46} shows the estimation error distribution. Besides, the similar EPM-based derivation is detailed in Appendix \ref{a-1}. 

\subsection{Errors Analysis of the Positioning Algorithm \ref{3D}}\label{V-C}
To investigate the positioning error, we expand \eqref{IV-0.9} into a unified polynomial form in terms of the estimates $\hat{u}_x$, $\hat{u}_y$, $\hat{u}_z$, and $\hat{\theta}_j$ as
\begin{equation}\label{IV-0.70}
	\begin{split}
	2(l_{j,x}-l_{1,x})\hat{u}_x+&2(l_{j,y}-l_{1,y})\hat{u}_y
	+ (\tan^2\hat{\theta}_i-\tan^2\hat{\theta}_1)\hat{u}_z^2 \\
	&=l_{j,x}^2-l_{1,x}^2+l_{j,y}^2-l_{1,y}^2, \,\,\,\,\,j=2,3,4
\end{split}
\end{equation}
and then we take the total differential of \eqref{IV-0.70} to analyze the error propagation as
\begin{equation}\label{IV-0.73}
	\begin{split}
		&(l_{j,x}\!-\!l_{1,x})\cdotp\! d{u}_x\!+\!(l_{j,y}\!-\!l_{1,y})\cdotp\!d{u}_y
		\!+\!{u}_z(\tan^2\!{\theta}_i\!-\!\tan^2\!{\theta}_1)\cdotp\! d{u}_z\\
		&={u}_z^2(\tan\!{\theta}_1\!\sec^2\!{\theta}_1\cdotp\! d{\theta}_1-\tan\!{\theta}_j\!\sec^2\!{\theta}_j\cdotp\! d{\theta}_j),j=2,3,4.
 	\end{split}
\end{equation}
By substituting the perturbations $\Delta{u}_x\approx d{u}_x$, $\Delta{u}_y\approx d{u}_y$, $\Delta{u}_z\approx d{u}_z$, and $\Delta{\theta}_j\approx d\theta_j$ into \eqref{IV-0.73}, we represent the differential equations in matrix form as
\begin{equation}\label{IV-0.71}
	\begin{split}
		&\begin{bmatrix}
			l_{2,x}-l_{1,x}&l_{2,y}-l_{1,y}&{u}_z(\tan^2{\theta}_2-\tan^2{\theta}_1) \\
			l_{3,x}-l_{1,x}&l_{3,y}-l_{1,y}&{u}_z(\tan^2{\theta}_3-\tan^2{\theta}_1) \\
			l_{4,x}-l_{1,x}&l_{4,y}-l_{1,y}&{u}_z(\tan^2{\theta}_4-\tan^2{\theta}_1) \\
		\end{bmatrix}
		\begin{bmatrix}
			\Delta{u}_x\\
			\Delta{u}_y\\
			\Delta{u}_z
		\end{bmatrix} \\
		&={u}_z^2
		\begin{bmatrix}
			\tan{\theta}_1\sec^2{\theta}_1\Delta{\theta}_1-\tan{\theta}_2\sec^2{\theta}_2\Delta{\theta}_2 \\
			\tan{\theta}_1\sec^2{\theta}_1\Delta{\theta}_1-\tan{\theta}_3\sec^2{\theta}_3\Delta{\theta}_3 \\
			\tan{\theta}_1\sec^2{\theta}_1\Delta{\theta}_1-\tan{\theta}_4\sec^2{\theta}_4\Delta{\theta}_4
		\end{bmatrix}.
	\end{split}
\end{equation}
\begin{figure*}[t]
	\centering
	\begin{equation}\label{IV-0.72}
		\begin{split}
			&\!\underbrace{\begin{bmatrix}
					\!\Delta{u}_x\!\\
					\!\Delta{u}_y\!\\
					\!\Delta{u}_z\!
			\end{bmatrix}}_{\Delta \mathbf{u}}\!\!\!=\!\!{u}_z^2\!
			{\underbrace{\begin{bmatrix}
						l_{1,x}\!\!-\!l_{2,x}&\!\!\!l_{1,y}\!\!-\!l_{2,y}&\!\!\!{u}_z(\tan^2{\!\theta}_1\!\!-\!\tan^2{\!\theta}_2) \\
						l_{1,x}\!\!-\!l_{3,x}&\!\!\!l_{1,y}\!\!-\!l_{3,y}&\!\!\!{u}_z(\tan^2{\!\theta}_1\!\!-\!\tan^2{\!\theta}_3) \\
						l_{1,x}\!\!-\!l_{4,x}&\!\!\!l_{1,y}\!\!-\!l_{4,y}&\!\!\!{u}_z(\tan^2{\!\theta}_1\!\!-\!\tan^2{\!\theta}_4) \\
				\end{bmatrix}}_{\mathbf{M}}}^{\!\!\!-\!1} \!\!
			\underbrace{\begin{bmatrix}
					\!-\!\tan{\!\theta}_1\!\sec^2{\!\theta}_1
					&\!\!\!\tan{\!\theta}_2\!\sec^2{\!\theta}_2
					&\!\!\!0
					&\!\!\!0 \\
					\!-\!\tan{\!\theta}_1\!\sec^2{\!\theta}_1
					&\!\!\!0
					&\!\!\!\tan{\!\theta}_3\!\sec^2{\!\theta}_3
					&\!\!\!0 \\
					\!-\!\tan{\!\theta}_1\!\sec^2{\!\theta}_1
					&\!\!\!0
					&\!\!\!0
					&\!\!\!\tan{\!\theta}_4\!\sec^2{\!\theta}_4
			\end{bmatrix}}_{\mathbf{\Omega}}
			\!\!\!\underbrace{\begin{bmatrix}
					\Delta{\theta}_1\\
					\Delta{\theta}_2\\
					\Delta{\theta}_3\\
					\Delta{\theta}_4
			\end{bmatrix}}_{\Delta \boldsymbol{\theta}_T}
		\end{split}
	\end{equation}
	\vspace{-55 pt}
	{\noindent} \rule[-40 pt]{18cm}{0.1em}
\end{figure*}
By solving the matrix equation in \eqref{IV-0.71}, the positioning error vector $\Delta\mathbf{u}=[\Delta{u}_x,\Delta{u}_y,\Delta{u}_z]^T$ is explicitly derived to establish the linear mapping from $\Delta \boldsymbol{\theta}_T$ to $\Delta \mathbf{u}$ in \eqref{IV-0.72} on the top of the next page. Given that the AOA estimation error is zero-mean, the expectation of the positioning error is obtained as
\begin{equation}
	\mathbb{E}[\Delta\mathbf{u}]=u_z^2\mathbf{M}^{-1}\mathbf{\Omega}\mathbb{E}[\Delta \boldsymbol{\theta}_T]=\mathbf{0}
\end{equation} 
where $\mathbf{M}$ and $\mathbf{\Omega}$ were defined in \eqref{IV-0.72}. Therefore, the covariance matrix of $\Delta\mathbf{u}$ can be simplified as
\begin{equation}\label{IV-0.64}
	\begin{split}
		\mathbf{\Sigma}_{\Delta\mathbf{u}} =&\mathbb{E}[\Delta\mathbf{u}\Delta\mathbf{u}^T]
		=u_z^4\mathbf{M}^{-1}\mathbf{\Omega}\mathbf{\Sigma}_{\Delta \boldsymbol{\theta}_T}(\mathbf{M}^{-1}\mathbf{\Omega})^T
	\end{split}
\end{equation}
and the MSE and the root mean square error (RMSE) of 3D positioning estimation error $\Delta\mathbf{u}$ can be obtained as
\begin{equation}\label{IV-0.49}
	\begin{split}
		&\mathbb{E}\{\lVert \Delta\mathbf{u} \rVert^2 \}
		=\mathrm{tr}\{ \mathbf{\Sigma}_{\Delta\mathbf{u}}\},  \\
		&\mathrm{RMSE}=\sqrt{\mathrm{tr}\{ \mathbf{\Sigma}_{\Delta\mathbf{u}}\}}.
	\end{split}
\end{equation}
Equations \eqref{IV-0.72}$-$\eqref{IV-0.49} show the estimated positioning error and its statistical distribution. By analyzing \eqref{IV-0.72}, several insightful findings are revealed. First, the positioning error is highly sensitive to the angle $\theta_j$. When $\theta_j \approx 90^\circ$, the term $\tan\theta_j\sec^2\theta_j$ approaches infinity, leading to an extremely large positioning error. Under this condition, the receiver is located far from the LED array, which degrades the localization accuracy. Second, a larger vertical distance $u_z$ increases the positioning error. This is because a longer propagation distance reduces the received signal power and consequently decreases the SNR. Third, a collinear deployment of the four LED arrays leads to $l_{j}-l_{1}=0$ and drives the coefficient matrix $\mathbf{M}$ toward singularity, causing a severe positioning error,  which validates the determinant analysis of $\det(\hat{\mathbf{\Psi}})$ in \eqref{IV-0.10}. Additionally, a larger AOA estimation error $\Delta \boldsymbol{\theta}_T$ leads to a higher positioning error, where $\Delta \boldsymbol{\theta}_T$ is detailed analyzed in \eqref{IV-0.34}.

\subsection{The CRB for the Positioning Error}\label{V-D}
To calculate the Fisher information matrix (FIM), the PDF of $\hat{\boldsymbol{\theta}}_T$ in the 3D scenario can be calculated as
\begin{equation}\label{IV-0.66}
	\begin{split}
		f(\hat{\boldsymbol{\theta}}_T;\mathbf{u})
		&= \frac{1}{(2\pi)^2 \vert\mathbf{\Sigma}_{\Delta \boldsymbol{\theta}_T}\vert^{1/2}} \\
		&\cdotp \mathrm{exp} \left[-\frac{1}{2}\left(\hat{\boldsymbol{\theta}}_T-\boldsymbol{\theta}_T \right)^T\mathbf{\Sigma}^{-1}_{\Delta \boldsymbol{\theta}_T} \left(\hat{\boldsymbol{\theta}}_T-\boldsymbol{\theta}_T \right)\right].\\	
	\end{split}
\end{equation}
We calculate the logarithm likelihood function of $f(\hat{\boldsymbol{\theta}}_T;\mathbf{u})$ as
\begin{equation}\label{IV-0.67}
	\begin{split}
		\ln f(\hat{\boldsymbol{\theta}}_T;\mathbf{u}) 
		&=\ln\left(\frac{1}{(2\pi)^2 \vert\mathbf{\Sigma}_{\Delta \boldsymbol{\theta}_T}\vert^{1/2}} \right) \\
		&-\frac{1}{2}\left(\hat{\boldsymbol{\theta}}_T-\boldsymbol{\theta}_T \right)^T\mathbf{\Sigma}^{-1}_{\Delta \boldsymbol{\theta}_T} \left(\hat{\boldsymbol{\theta}}_T-\boldsymbol{\theta}_T \right).\\
	\end{split}
\end{equation} 
Since $\Delta \boldsymbol{\theta}_T$ follows a zero-mean multivariate Gaussian distribution in \eqref{IV-0.27}, the FIM can be compactly expressed as
\begin{equation}\label{IV-0.55}
	\begin{split}
		\mathbf{F}_{\mathbf{u}} &= \mathbb{E}\left[  \frac{ \partial\ln f(\hat{\boldsymbol{\theta}}_T;\mathbf{u}) }{\partial \mathbf{u}} \left(\frac{ \partial \ln f(\hat{\boldsymbol{\theta}}_T;\mathbf{u})}{\partial \mathbf{u}}\right)^T\right] \\
		&=\left(\frac{ \partial \boldsymbol{\theta}_{T} }{ \partial \mathbf{u} }\right)^T\mathbf{\Sigma}_{\Delta \boldsymbol{\theta}_T}^{-1}  \underbrace{\left( \frac{ \partial \boldsymbol{\theta}_T }{ \partial \mathbf{u}}\right)}_{\mathbf{J}} 
	\end{split}
\end{equation}
where $\mathbf{J}$ is the $4 \times 3$ Jacobian matrix and can be calculated as
\begin{equation}\label{IV-0.56}
	\begin{split}
		\mathbf{J}\!=&
	\frac{-1}{u_z}\!\!\begin{bmatrix}
		\cos\! \zeta_1\cos^2\! \theta_{T1} & 	\sin\! \zeta_1\cos^2 \!\theta_{T1}& \sin\! \zeta_1\cos\! \theta_{T1} \\
		\cos\! \zeta_2\cos^2\! \theta_{T2} & 	\sin\! \zeta_2\cos^2 \!\theta_{T2}& \sin\! \zeta_2\cos\! \theta_{T2} \\
		\cos \!\zeta_3\cos^2\! \theta_{T3} & 	\sin\! \zeta_3\cos^2 \!\theta_{T3}& \sin\! \zeta_3\cos\! \theta_{T3} \\
		\cos \!\zeta_4\cos^2\! \theta_{T4} & 	\sin\! \zeta_4\cos^2 \!\theta_{T4}& \sin\! \zeta_4\cos\! \theta_{T4} \\
	\end{bmatrix}
	\end{split}
\end{equation}
where 
\begin{equation}
	\begin{split}
		&\cos\zeta_j=\frac{\Delta x_j}{\sqrt{\Delta x_j^2+\Delta y_j^2}}, 
		\sin\zeta_j=\frac{\Delta y_j}{\sqrt{\Delta x_j^2+\Delta y_j^2}},\\
		&\Delta x_j=l_{j,x}-u_x, \Delta y_j=l_{j,y}-u_y.
	\end{split}
\end{equation}
Consequently, the CRB matrix is expressed as 
\begin{equation}\label{IV-0.58}
	\mathrm{CRB}=\mathbf{F}_{\mathbf{u}}^{-1}=\left( \mathbf{J}^T \mathbf{\Sigma}_{\Delta \boldsymbol{\theta}_{T}}^{-1} \mathbf{J} \right)^{-1}.
\end{equation}
The CRB matrix is calculated by the Jacobian matrix in \eqref{IV-0.56}, when the azimuth angle $\zeta_j$ approaches $0^\circ$ or $90^\circ$ and $\theta_j$ approaches $90^\circ$, at least one column of the Jacobian matrix approaches zero, causing the CRB to lose its constraint capability on the positioning error. Therefore, a non-collinear deployment of the LED array is strictly required.
Furthermore, the positioning error bound (PEB) is calculated as the square root of the CRB trace 
\begin{equation}\label{IV-0.69}
	\mathrm{PEB}=\sqrt{\mathrm{tr}\mathrm{(CRB)}}.
\end{equation}
The PEB quantifies the minimum achievable RMSE for any unbiased estimator of the receiver’s position $\mathbf{u}$ and represents the information-theoretic lower bound, which provides a rigorous benchmark for the RMSE of the receiver coordinate estimation.
\begin{table*}[t!]
	\centering
	\caption{The normalized radiation patterns of the LED fitted by different models}	
	\label{TableI}
	\renewcommand\arraystretch{1}
	\tabcolsep=0.1cm
	\begin{threeparttable}[b]
		\begin{tabular}{p{0.8cm}|c|cccc}
			\toprule\toprule
			\multicolumn{2}{c|}{Fitting Models} 
			& \cite{kahn1997wireless} 
			& LAM in \cite{cossu2011visible} 
			& \makecell{TPM (This work)} 
			& \makecell{EPM (This work)} \\
			\midrule
			\multicolumn{2}{c|}{Expression of $G(\theta)$}
			& $\cos(\theta) \cdot\mathrm{rect}^1\left( \frac{\theta}{\theta_F}\right)$
			& $\cos^m\theta$
			& $\alpha_{T}\cos^{2t}(\theta)+\beta_{T}\cos^{t}(\theta)+\gamma_{T}$
			& $\alpha_{E}\mathrm{exp}(2k\theta)+\beta_{E}\mathrm{exp}(k\theta)+\gamma_{E}$ \\
			\midrule
			\multicolumn{2}{c|}{Radiation Angle}
			& $[0,\theta_F]$
			& $[0,\frac{\pi}{2}]$
			& $[0,\frac{\pi}{2}]$
			& $[0,\frac{\pi}{2}]$ \\
			\midrule
			\multirow{8}{*}{\centering\rotatebox[origin=c]{90}{
					\begin{tabular}{@{}c@{}}
						Fitted MSE and \\ 
						parameters for  
						LEDs
			\end{tabular} }}
			& \multirow{2}{*}{GW-CSBRM3} & 0.029 & 0.018 & 0.002   & 0.004   \\
			& & N/A	    & $m$=0.646  & \makecell{$\alpha_T$=-2.25;~$\beta_T$=2.96;~$\gamma_T$=0.082;~$t$=2} & \makecell{$\alpha_E$=-24.2;~$\beta_E$=42.89;~$\gamma_E$=-18;~$k$=-0.25} \\
			\cmidrule{2-6} 
			& \multirow{2}{*}{KW-SITQA1} & 0.17  & 0.13  & 0.00042 & 0.00014 \\
			& & N/A    & $m$=45.28  & \makecell{$\alpha_T$=-0.81;~~$\beta_T$=0.56;~$\gamma_T$=0.71;~$t$=2} & \makecell{$\alpha_E$=-11.85;~$\beta_E$=19.32;~$\gamma_E$=-7.1;~$k$=-0.2} \\
			\cmidrule{2-6} 
			& \multirow{2}{*}{GD-CSBRM}  & 0.057 & 0.042 & 0.0074  & 0.0065  \\
			& & N/A    & $m$=0.646  & \makecell{$\alpha_T$=-2.69;~$\beta_T$=3.18;~$\gamma_T$=0.097;~$t$=2} & \makecell{$\alpha_E$=-39.59;~$\beta_E$=70.44;~$\gamma_E$=-30.37;~$k$=-0.2} \\
			\cmidrule{2-6} 
			& \multirow{2}{*}{KW-SITRA1} & 0.21  & 0.40  & 0.00053 & 0.00053 \\
			& & N/A    & $m$=11.14  & \makecell{$\alpha_T$=-0.72;~$\beta_T$=0.33;~$\gamma_T$=0.74;~$t$=2} & \makecell{$\alpha_E$=-10.22;~$\beta_E$=15.9;~$\gamma_E$=-5.41;~$k$=-0.2} \\
			\bottomrule\bottomrule
		\end{tabular}
		\begin{tablenotes}
			\item[1] $\mathrm{rect}(\cdot)$ is the rectangular function defined by $\mathrm{rect}(x)=1$ for $ \vert x\vert\leq 1$, and otherwise, $\mathrm{rect}(x)=0$;
		\end{tablenotes}
	\end{threeparttable}
	\vspace{-15 pt}
\end{table*}
\section{Simulation Results}\label{VI} 
\begin{figure}[!tb]
	\centering
	\subfigure[The packaged GD-CSBRM LED and its different fitting results, where $m=0.646$, $t=2,~k=-0.2$.] {\includegraphics[scale=0.3]{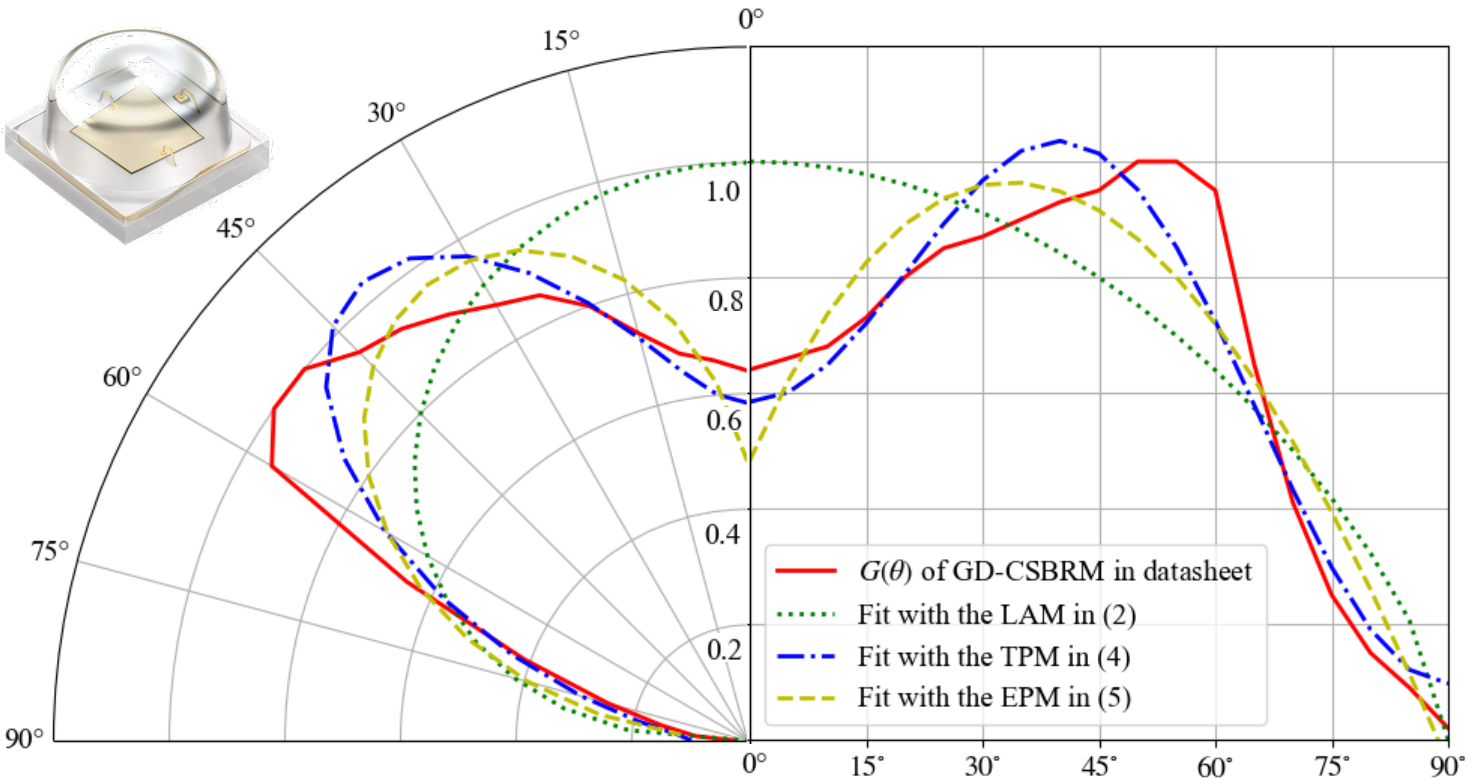}\label{LED1}} \\
	\subfigure[The packaged LED GW-CSBRM3 and its different fitting results, where $m=0.646$, $t=2,~k=-0.25$.] 
	{\includegraphics[scale=0.3]{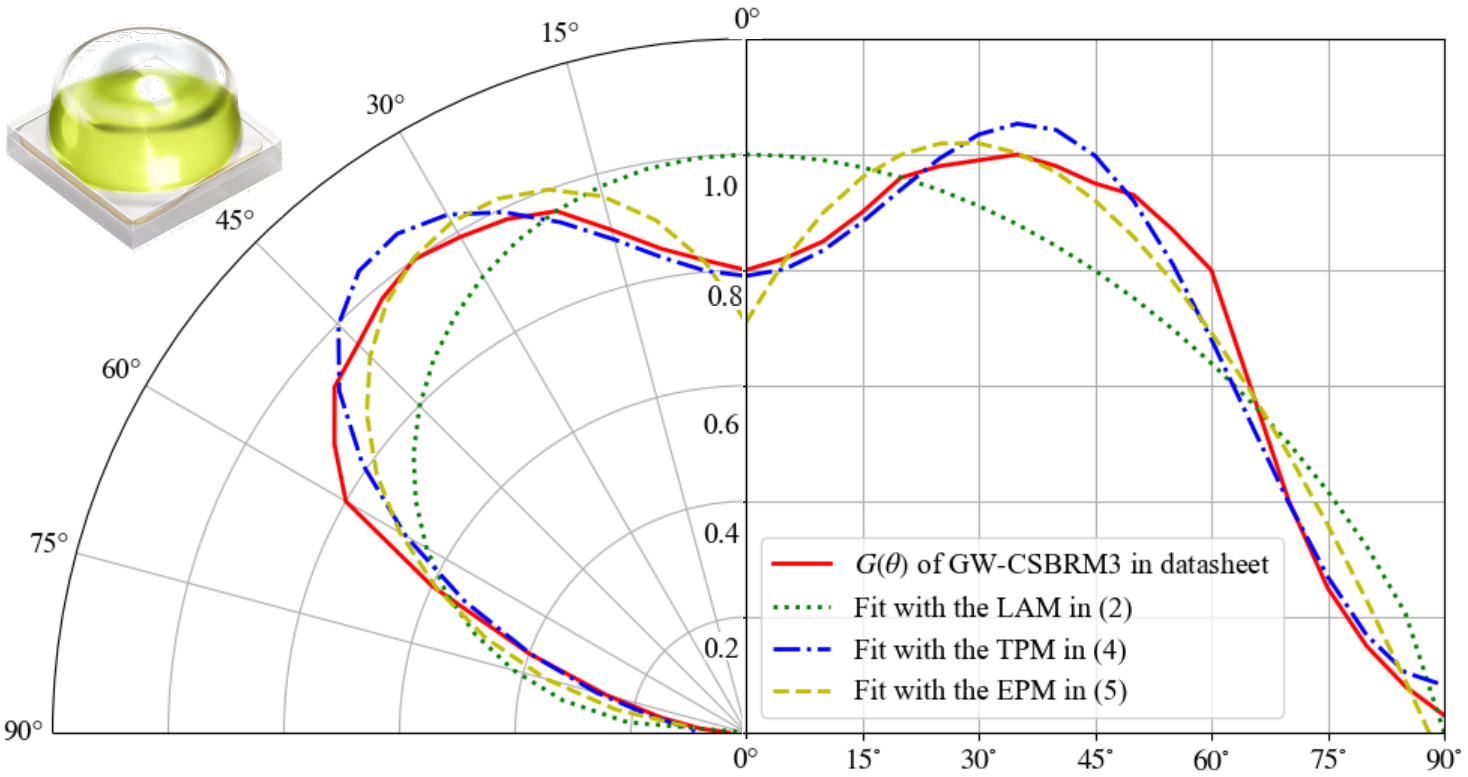}\label{LED2}} \\
	\subfigure[The packaged SITRA1.SK LED and its different fitting results, where $m=11.14$, $t=2,~k=-0.2$.] 
	{\includegraphics[scale=0.3]{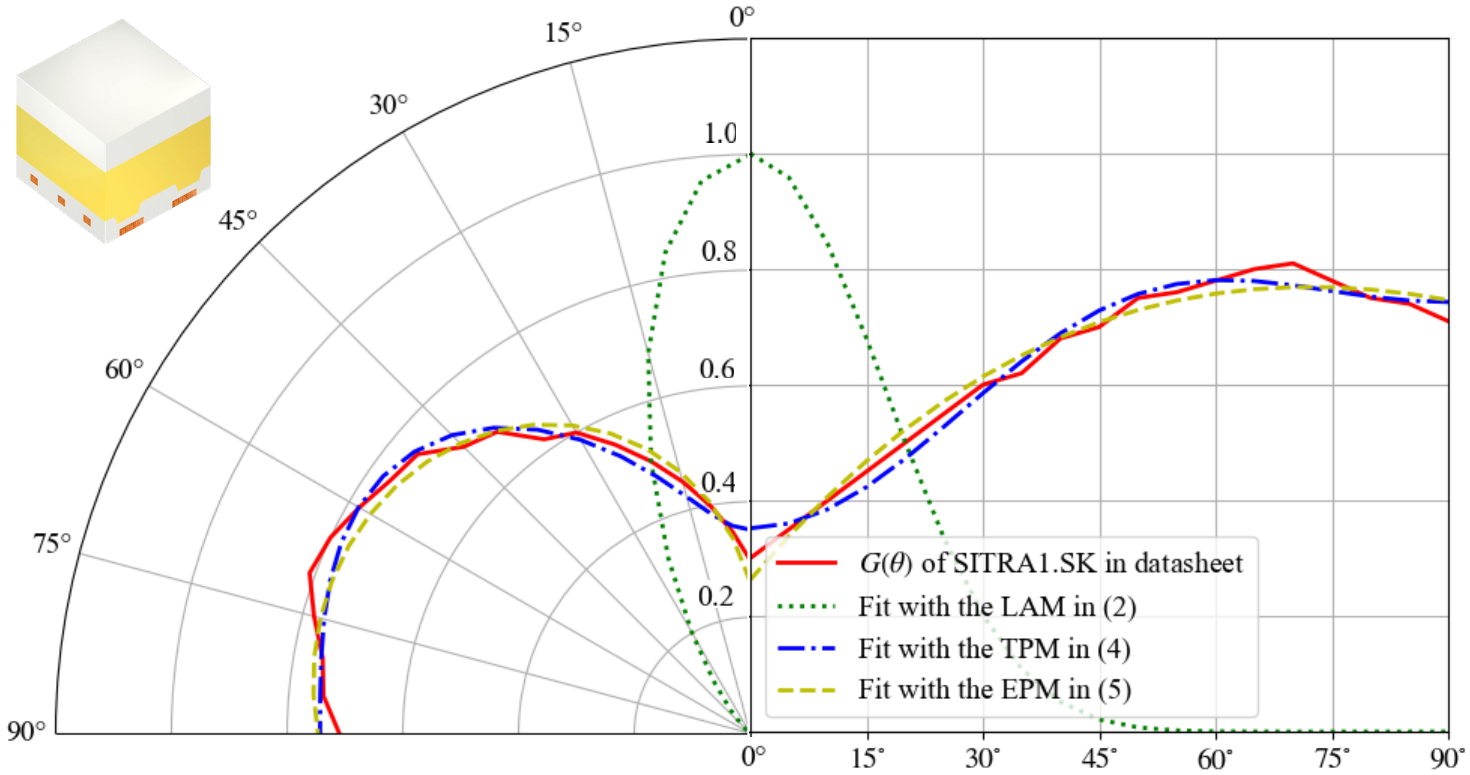}\label{LED4}} 
	\caption{Radiation pattern fitting results for various LEDs, compared with different models in Table \ref{TableI}.}
	\label{LEDs}
	\vspace{-12 pt}
\end{figure}
\subsection{The Comparison Among the Two Generalized Models and the LAM}\label{VI-A} 
Table \ref{TableI} summarizes the fitting accuracy of four LED radiation models on four off-the-shelf devices, evaluated by the MSE between model predictions and datasheet.
The data indicates that the two proposed models, TPM and EPM, achieve significantly lower MSE values than the existing LAM. For narrow-beam LEDs, the MSE of the proposed models is reduced by more than two orders of magnitude relative to the Lambertian model. 
These accurate radiation models lay a foundation for subsequent AOA and positioning performance evaluation.

Fig. \ref{LEDs} shows the radiation patterns of three off-the-shelf LEDs (GD-CSBRM, GW-CSBRM3 and SITRA1.SK) and their package models, and the radiation patterns are fitted by the traditional LAM and the two proposed models. The first two LEDs are covered by lenses with different shapes, which contributes to the unusual radiation patterns. The third LED has a cubic structure with a non-transparent upper surface, and the light radiates outwards from the side. In contrast to the traditional LAM in \eqref{II-0.2} which relies on a single parameter, the proposed generalized models in \eqref{II-0.4} and \eqref{II-0.5} utilize four parameters to provide enhanced modeling flexibility. 
The TPM exhibits greater versatility in characterizing a wide range of off-the-shelf LEDs, as its mathematical formulation encompasses the LAM as a special case. Concurrently, the EPM delivers superior precision when fitting radiation patterns where the peak gain occurs at non-normal incidence as shown in Fig. \ref{LED1} and Fig. \ref{LED2}.
Besides, these generalized models accurately characterize unconventional radiation patterns where the intensity increases with the radiation angle as shown in Fig. \ref{LED4}.
Since this specific property cannot be captured by the LAM, the proposed approach is particularly well-suited for specialized LEDs used in automotive tail lights and large-screen backlighting.

\begin{figure}[tb]
	\centering
	\subfigure[The ${G}_{Ti}(\theta)$ estimated by the TPM in \eqref{II-0.4} are calculated by $t=2$ and $\alpha_{S1}=-2.3,~\beta_{S1}=3.0,~\gamma_{S1}=0.08 $ and $\alpha_{S2}=0.5,~\beta_{S2}=0.5,~\gamma_{S2}=0.008$ and $\alpha_{S3}=-1.4,~\beta_{S3}=2.2,~\gamma_{S3}=0.2$.] {\includegraphics[scale=0.5]{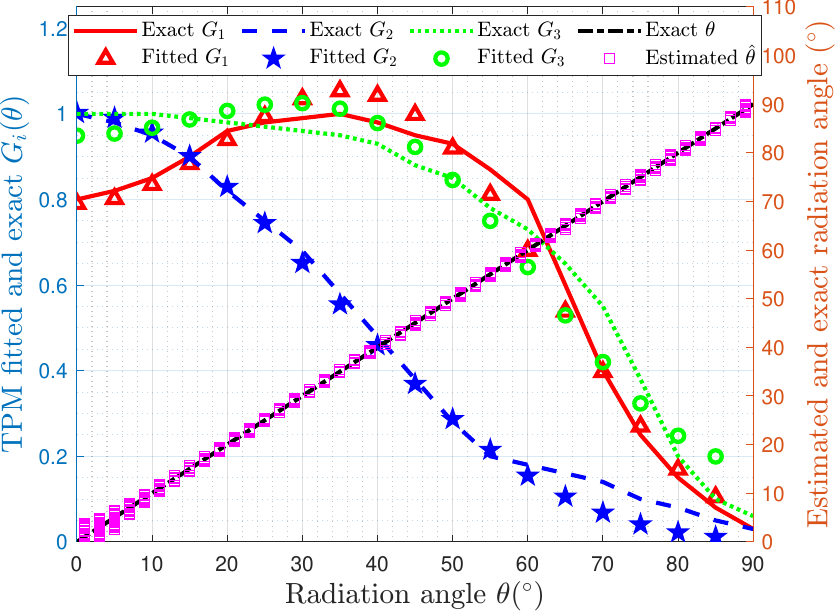}\label{TPM_theta}} \\
	\subfigure[The ${G}_{Ei}(\theta)$ estimated by the EPM in \eqref{II-0.5} are calculated by $k=-0.5$ and $\alpha_{E1}=-9.0,~\beta_{E1}=14.4,~\gamma_{E1}=-4.7 $ and $\alpha_{E2}=-0.1,~\beta_{E2}=2.4,~\gamma_{E2}=-1.1$ and $\alpha_{E3}=-6.3,~\beta_{E3}=10.6,~\gamma_{E3}=-3.4$.] {\includegraphics[scale=0.5]{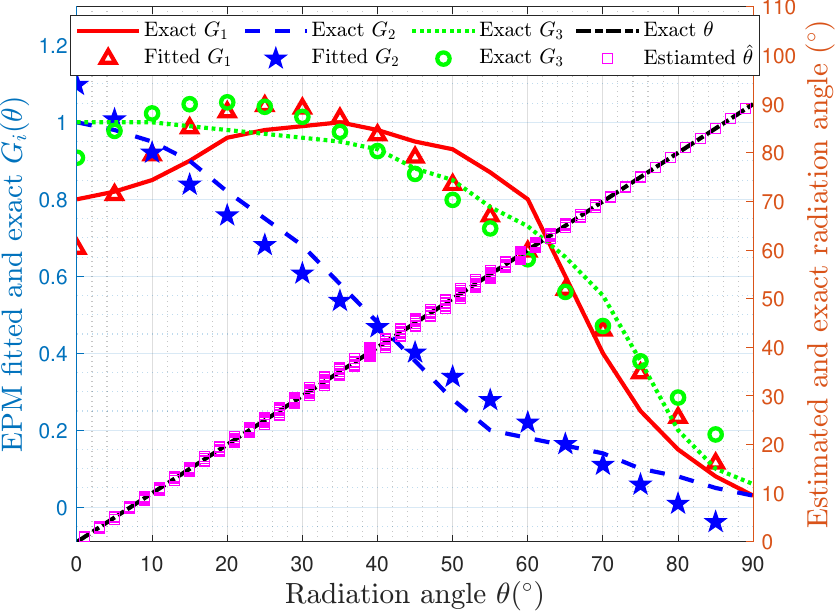}\label{EPM_theta}}
	\subfigure[The ${G}_{Ei}(\theta)$ estimated by the LAM in \eqref{II-0.2} are calculated by $m_1=0.464$ and $m_2=2.6$ and $m_3=0.464$.] {\includegraphics[scale=0.5]{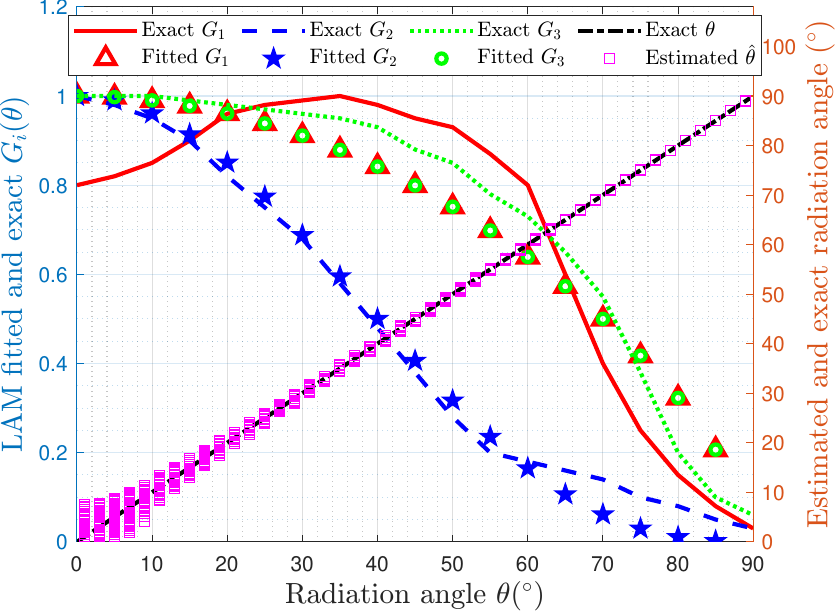}\label{LAM_theta}}
	\caption{The estimated radiation angles and the approximated normalized radiation patterns of different LEDs with LAM and two proposed models. The received photocurrents from each LED in \eqref{II-0.2}, \eqref{II-0.6a} and \eqref{II-0.6b} are calculated by $G_{\max,1}=G_{\max,2}=G_{\max,3}=1~\mathrm{A/W}$,~$P_\mathrm{t}=1~\mathrm{W}$ and SNR = 25 dB.}
	\label{Fig_AOA}
	\vspace{-12 pt}
\end{figure}
\vspace{-8 pt}
\subsection{AOA Estimation}\label{VI-B}
\begin{figure}[t]
	\centering
	\includegraphics[scale=0.355]{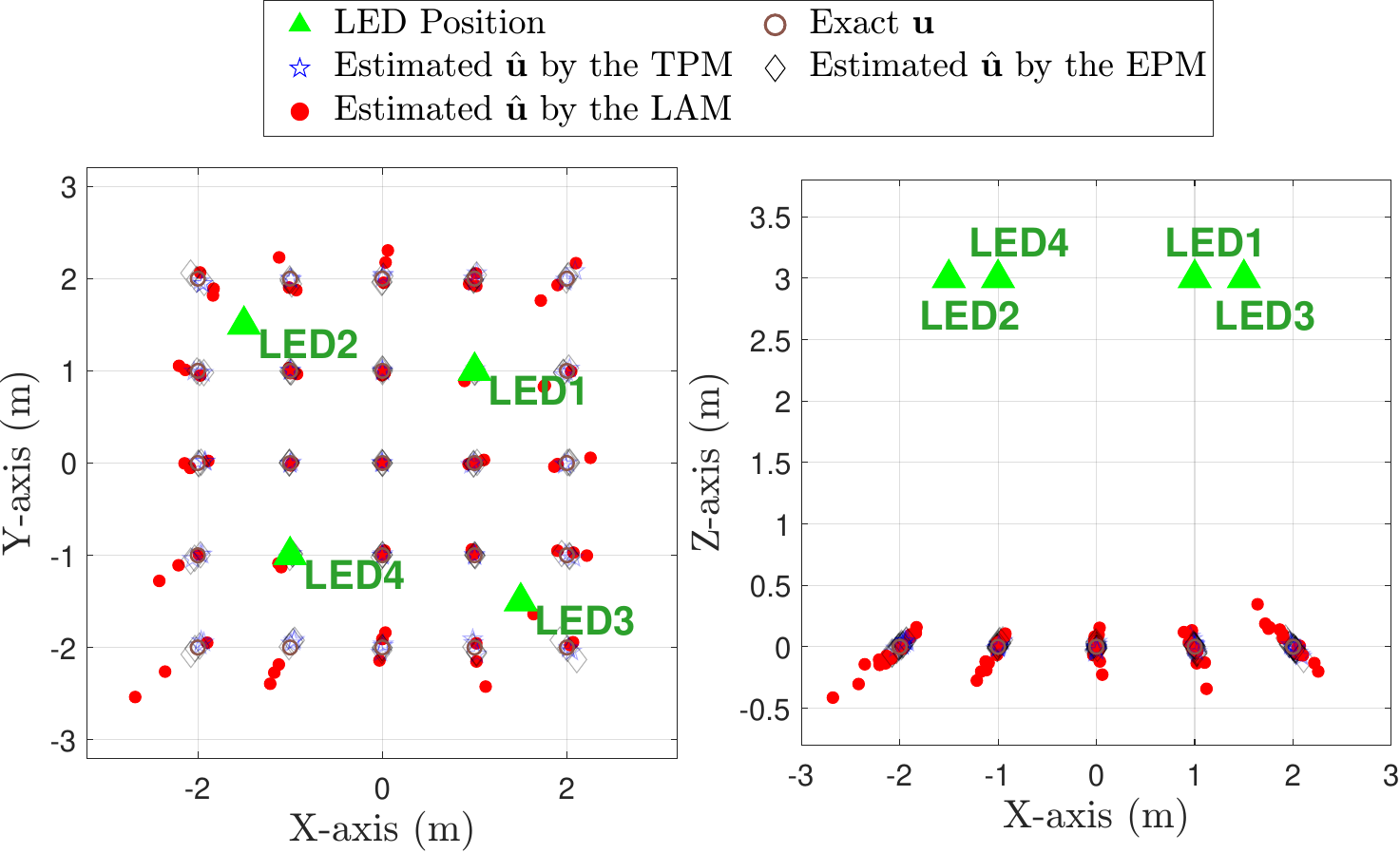}
	\caption{The estimated results distribution estimated by the TPM, EPM and LAM. The brown circles denote the exact receiver positions, while the blue stars, black diamonds and red dots represent the estimation results calculated by the proposed TPM, EPM and LAM, respectively. The coordinates of the four anchor LED arrays are positioned at (1, 1, 3)$^T$ m, (-1.5, 1.5, 3)$^T$ m, (1.5, -1.5, 3)$^T$ m and (-1, -1, 3)$^T$ m.}
	\label{3D_3x3}
	\vspace{-12 pt}
\end{figure}
As aforementioned in Section \ref{VI-A}, the two proposed generalized Lambertian models have been validated to accurately characterize various LED radiation patterns compared with the LAM. 
Based on these models, we perform AOA estimation and conduct simulations using three LEDs, including LED$_1$ (GW-CSBRM3), LED$_2$ (GW-CS8PM1.PM) and LED$_3$ (GW-CSHPM1.CM), which corresponds to three radiation light angle gains ${G}_{1}(\theta),{G}_{2}(\theta)$ and ${G}_{3}(\theta)$ in Fig. \ref{Fig_AOA}.
The left axis is about different LEDs' ${G}_{i}(\theta)$ approximated by \eqref{II-0.2}, \eqref{II-0.4} and \eqref{II-0.5}. The right axis is about the estimated radiation angles and their distribution generated by the AOA estimation algorithms. 
The fitting parameters of the approximated normalized radiation patterns are shown under the figure.
Figure \ref{TPM_theta} shows the exact and TPM-fitted ${G}_{i}(\theta)$ for three different LEDs. The magenta squares show the distribution of the Monte Carlo estimated $\hat{\theta}$ results around the true angles $\theta$ and the mean absolute error (MAE) of AOA estimation can achieve 0.007$^\circ$ at an SNR of 25 dB.
Figure \ref{EPM_theta} shows the estimations of angles by the EPM and the MAE error can achieve 0.002$^\circ$ at an SNR of 25 dB, which is more accurate than the TPM. Figure \ref{LAM_theta} shows the estimations of angles by the LAM model and the MAE is about 0.0524$^\circ$ at an SNR of 25 dB, which is noticeably less accurate than the two proposed schemes. As highlighted by the marked regions, the largest angle errors are concentrated at small radiation angles between $0^\circ$ and $30^\circ$.
This precision bottleneck directly corresponds to the poorly fitted curves of $G_1$, where the LAM fails to match the actual multi-lens optical radiation pattern and thus leads to large AOA estimation errors and poor positioning performance.
The results in Fig. \ref{Fig_AOA} validate the superior performance of the proposed generalized Lambertian models over the LAM in characterizing LED radiation patterns and achieving high accuracy of the AOA estimation. Such precision underpins the reliability of angle measurements, laying a robust foundation for the subsequent high-precision positioning.

\subsection{3D Positioning Estimation}

Fig. \ref{3D_3x3} plots the exact receiver positions and their corresponding 3D Monte Carlo simulation coordinates calculated by the TPM, EPM and LAM from both top and front perspectives. The simulation settings are shown under the figure. Simulation results confirm the superiority of the proposed TPM and EPM over the LAM on the $z=0$ plane across a 2.5 $\times$ 2.5 $\text{ m}^2$ area. Specifically, the TPM and EPM yield average RMSEs of 0.056 m and 0.059 m with a 1 m resolution and an SNR of 30 dB, whereas the LAM error degrades to 0.24 m.
Among the three schemes, the VLP system achieves high positioning precision in the central region beneath the LED arrays, where small angles ensure high received signal power and tightly clustered coordinate estimations. 
In contrast, localization accuracy deteriorates significantly toward the peripheral areas. This spatial degradation occurs because the increasing radiation angles at the boundaries drastically attenuate the received power, reducing the localized SNR and amplifying the system sensitivity to noise. Strikingly, while this noise causes the LAM estimations to become severely scattered clusters, the two proposed schemes successfully suppress these distortions to maintain centimeter-level positioning precision.

\begin{figure}[t]
	\centering
	\includegraphics[scale=0.5]{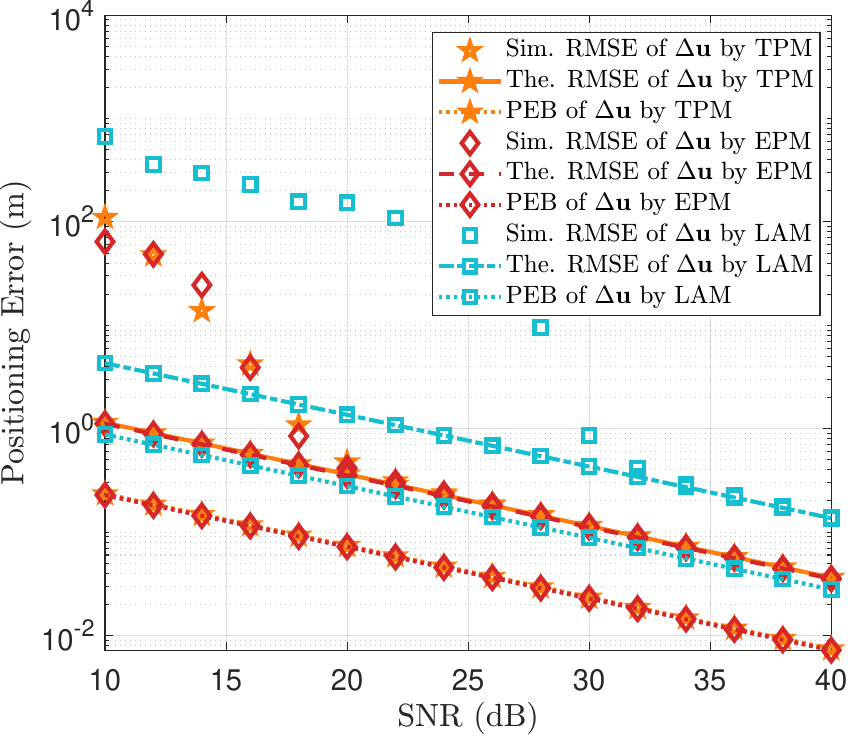} 
	\caption{Positioning performance comparison among the TPM, EPM and LAM in terms of simulated RMSE, theoretical RMSE and PEB.}
	\label{CRB_total}
	\vspace{-10 pt}
\end{figure}

Fig. \ref{CRB_total} illustrates the positioning performance comparison among the TPM, EPM, and LAM across varying SNR ranges. The evaluation considers the simulated RMSE, the theoretical RMSE derived in \eqref{IV-0.49}, and the PEB formulated in \eqref{IV-0.69}, across an SNR range spanning from 10 dB to 40 dB.
All three positioning schemes exhibit a consistent monotonic decline in positioning errors as the SNR scales upward. The PEB curves outline the lower limits of the respective configurations. These limits remain tightly bounded below their corresponding simulated and theoretical RMSE values. Crucially, the simulated RMSEs of both the proposed TPM and EPM asymptotically match their respective theoretical derivations. In contrast, the simulated RMSE of the LAM diverges severely from its theoretical derivation, especially below 30 dB.
The excellent performance of the TPM and EPM comes from the high accuracy of their models under noisy conditions, which is already confirmed by Fig. \ref{Fig_AOA}. This model accuracy allows the theoretical values to match the simulation values perfectly. In contrast, the LAM exhibits large errors due to a severe model mismatch.
These numerical results confirm the high stability and performance of the proposed TPM and EPM for indoor VLP systems.

\begin{table*}[b]
	\centering
	\vspace{-15 pt}
	\caption{Representative points: 3D positioning error comparison (Sim.\ vs.\ Theo.)}
	\label{S_T}
	\renewcommand{\arraystretch}{1.1}
	\setlength{\tabcolsep}{0.07cm}
	\begin{threeparttable}[b]
		\resizebox{\textwidth}{!}{%
			\begin{tabular}{c|cc|cc|cc|cc|cc|cc|cc|cc|cc}
				\toprule
				 Position & 
				 \multicolumn{2}{c}{(0,-0.13,0)} & \multicolumn{2}{c}{(0,0,0)} & 
				 \multicolumn{2}{c|}{(2,2,0)} &
				 \multicolumn{2}{c}{(0,-0.13,0.5)} & \multicolumn{2}{c}{(0,0,0.5)} & \multicolumn{2}{c|}{(2,2,0.5)} &
				 \multicolumn{2}{c}{(0,-0.13,1)} & \multicolumn{2}{c}{(0,0,1)} &
				\multicolumn{2}{c}{(2,2,1)} \\
				\midrule
				Model & Sim. & Theo. & Sim. & Theo. & Sim. & Theo. &
				Sim. & Theo. & Sim. & Theo. & Sim. & Theo. &
				Sim. & Theo. & Sim. & Theo. & Sim. & Theo. \\
				\midrule
				TPM    & 0.013 & 0.012 & 0.011 & 0.012 & 0.093 & 0.090 &
				0.0095 & 0.0094 & 0.0096 & 0.0092 & 0.092 & 0.092 &
				0.0076 & 0.0075 & 0.0072 & 0.0074 & 0.099 & 0.099 \\
				EPM    & 0.012 & 0.012 & 0.012 & 0.011 & 0.095 & 0.093 &
				0.0091 & 0.0091 & 0.0097 & 0.0091 & 0.098 & 0.096 &
				0.0072 & 0.0073 & 0.0076 & 0.0072 & 0.10 & 0.10 \\
				LAM  & 0.043 & 0.041 & 0.043 & 0.041 & 0.44 & 0.41 &
				0.033 & 0.032 & 0.034 & 0.033 & 0.45 & 0.43 &
				0.027 & 0.026 & 0.026 & 0.026 & 0.51 & 0.47 \\
				\bottomrule
			\end{tabular}
		} 
	\end{threeparttable}
	\begin{tablenotes}
		\item[1] Simulation (Sim.) and theoretical (Theo.) average positioning errors within a $6\times6\times1.5\text{ m}^3$ area. \\TPM: Sim. = 0.076 m, Theo. = 0.076 m; EPM: Sim. = 0.074 m, Theo. = 0.074 m; LAM: Sim. = 0.32 m, Theo. = 0.28 m.
	\end{tablenotes}
\end{table*}

Table \ref{S_T} presents the 3D positioning errors calculated by TPM, EPM and LAM at nine representative coordinates within a $6 \times 6 \times 1.5\text{ m}^3$ area. These nine coordinates represent the geometric centers, symmetry centers, and edge corners determined by the LED arrangement, sampled across three distinct heights.
The simulated positioning errors tightly match the theoretical derivations across all evaluated positions, directly verifying the mathematical accuracy of the error propagation framework established in \eqref{IV-0.49}. Furthermore, both the TPM and EPM consistently present lower positioning errors compared to the LAM at every test coordinate. Specifically, the global average simulation errors reach 0.076 m for the TPM and 0.074 m for the EPM, whereas the LAM exhibits a much larger average error of 0.32 m. The spatial precision remains below 0.015 m at central coordinates but degrades to approximately 0.1 m at edge positions due to the low SNR. These numerical results demonstrate the superior accuracy of the proposed TPM and EPM over the LAM. Meanwhile, Table \ref{S_T} confirms that the derived closed-form expressions can reliably predict the positioning performance.

\section{Experimental Results}\label{VII}

\begin{figure}[tbp]
	\centering
	\includegraphics[scale=0.43]{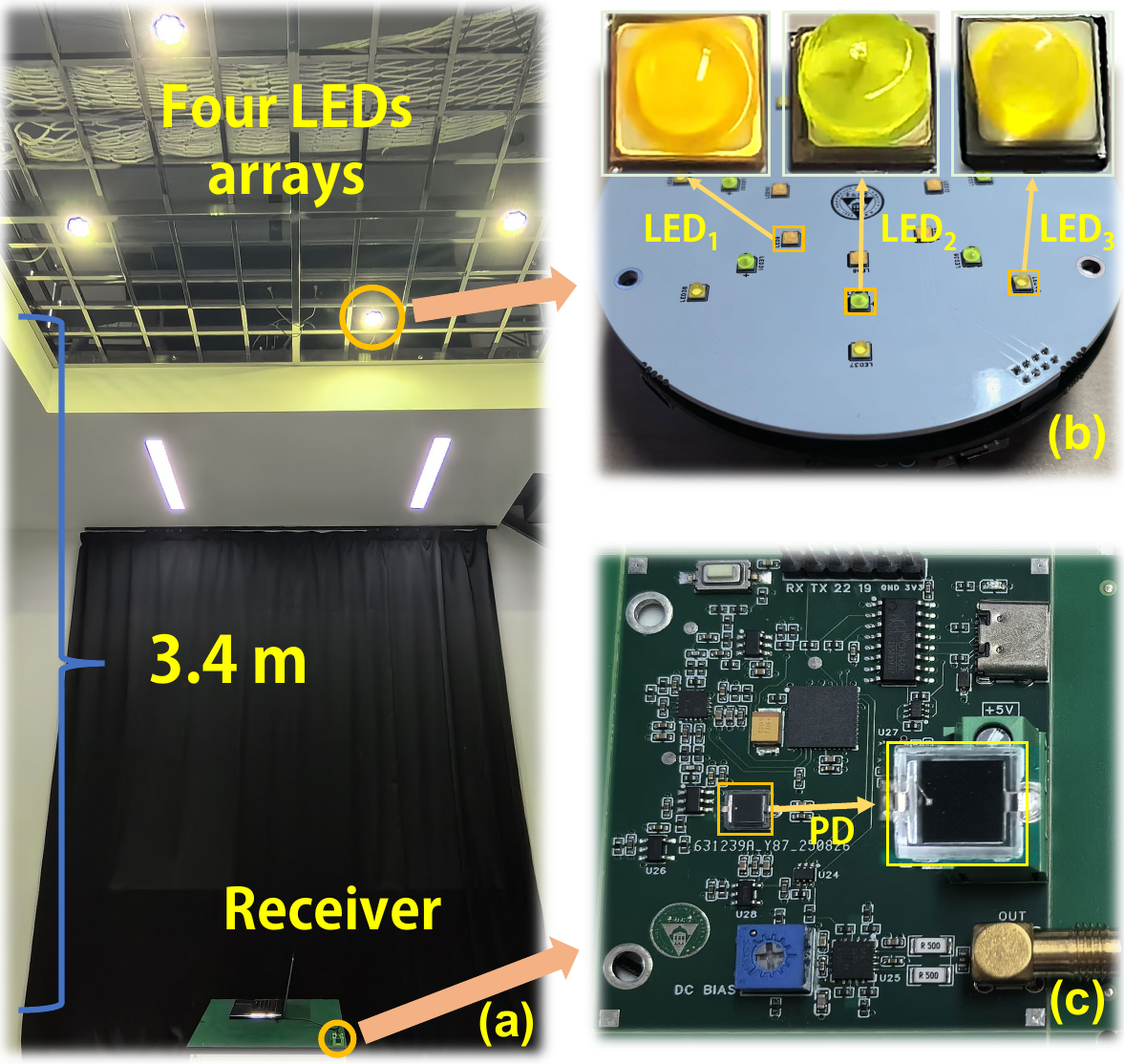}
	\caption{Hardware experiment platform. (a) is the experiment. (b) is the LED transmitter composed of three types of LEDs with lenses. (c) is the receiver with a horizontally placed PD.}
	\label{EXP_hardware}
	\vspace{-13 pt}
\end{figure}
The hardware experimental setup is illustrated in Fig. \ref{EXP_hardware}. The platform comprises four ceiling-mounted LED arrays and a receiver station equipped with a PD positioned on the desk. As shown in Fig. \ref{EXP_hardware}(a), each LED array is integrated in the ceiling at a height of $3.4\text{ m}$ and incorporates three distinct types of emitters: LED$_1$ (CSBRM3.HW), LED$_2$ (CS8PM1.PM), and LED$_3$ (CSHPM1.CM), each featuring unique lensing characteristics. The close-up views of LED$_1$, LED$_2$, and LED$_3$ in Fig. \ref{EXP_hardware}(b) explicitly reveal the non-uniform multi-lens encapsulations inherent to LEDs. The LED driver board, powered by an ESP32 microcontroller, is integrated within the array assembly. This unit is responsible for modulating the optical signals and managing power distribution, while leveraging WiFi connectivity for real-time control and signal update. 
The architecture of the AOA estimator is detailed in Fig. \ref{EXP_hardware}(c). The AOA estimator utilizes an ATMEGA328P MCU to sample the incident optical signals and calculate average intensity. The estimator unit consists of a horizontally oriented PD (BPW34), coupled with a $200\text{ k}\Omega$ transimpedance amplifier (TIA) to convert the generated photocurrent into voltage signals. Furthermore, the TIA stages incorporate blocking capacitors to effectively filter out low-frequency ambient light interference.
To mitigate multi-source interference, the four LED anchors are individually addressed and coordinated via a WiFi network using a Time-Division Multiplexing (TDM) strategy. In this sequential activation scheme, only one type of LED in one LED array is active per time slot while others remain in a silent off-state. This polling cycle continues until the receiver captures the photocurrent intensities from all four anchor LEDs. Subsequently, the TDM-based system estimates the independent AOA for each array and uses these values to calculate the precise $3\text{D}$ coordinates of the receiver.

\begin{figure}[t]
	\centering
	\includegraphics[scale=0.35]{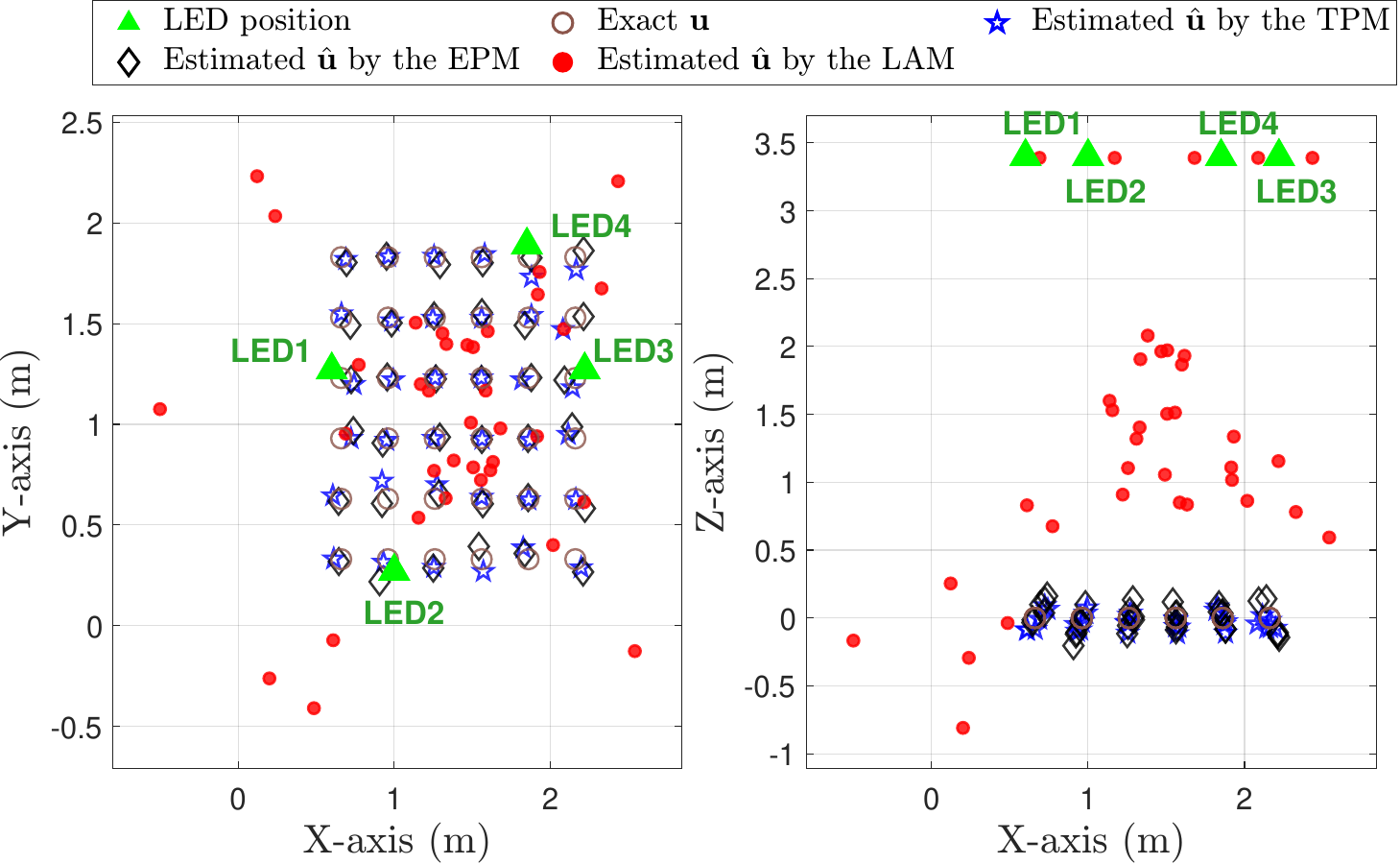}
	\caption{The positioning results of the receiver calculated by the TPM and LAM. The four LED arrays are denoted by green triangles and their coordinates are set at (0.6, 1.3, 3.4)$^T$ m, (1, 0.3, 3.4)$^T$ m, (2.2, 1.3, 3.4)$^T$ m and (1.85, 1.9, 3.4)$^T$ m. The brown circle denotes the exact position of the receiver. The blue star, dark diamond and red dot denote the average positioning result with the TPM, EPM and LAM, respectively. }
	\label{EXP_result}
	\vspace{-11 pt}
\end{figure}

Fig. \ref{EXP_result} quantifies the localization precision of TPM, EPM and LAM schemes using measured data collected across a 6$\times$6 sampling grid with an 0.3$ \text{ m}$ intersection. The experimental data reveals a dramatic accuracy divergence between the two proposed models and the LAM with the receiver translated across the floor plane fixed at $z$~=~0 beneath the four ceiling LEDs. 
Due to its inability to precisely model the practical LED radiation characteristics, the traditional LAM suffers from severe propagation model mismatch, which directly amplifies the mean positioning error to an unacceptable 1.6$\text{ m}$. Specifically, its estimated Z-coordinates scatter wildly between -1.0 m and 2.5 m away from the true height.
Conversely, by incorporating generalized radiation characterization, the proposed TPM and EPM reduce the average positioning error to a mere 6.83$\text{ cm}$ and 9.27$\text{ cm}$. 
Although edge regions suffer from reduced SNR and higher AOA noise sensitivity, the proposed TPM and EPM still achieve centimeter-level accuracy in practical VLP applications.
\section{Conclusion}\label{VIII}

In this work, we propose two generalized Lambertian models, named the TPM and the EPM, to achieve high precision characterization of practical LED radiation patterns. Compared with the traditional LAM, both developed models deliver significantly accurate fitting results for off-the-shelf LEDs' radiation patterns. Leveraging these generalized Lambertian models, AOA estimation algorithms are established to construct the 3D indoor positioning scheme. Furthermore, closed-form error analysis is performed to derive some expressions for the positioning errors in terms of both the RMSE and the CRB. Extensive evaluation results reveal that the positioning precision peaks at the geometric center beneath the symmetrically deployed ceiling LED coordinates and gradually degrades toward the peripheral boundaries. Monte Carlo simulations validate the numerical accuracy of our theoretical formulations. Hardware experimental results demonstrate a centimeter-level average positioning accuracy of 6.8$\text{ cm}$ within a realistic 2$\times$2$\times$3.4$\text{ m}^3$ test environment. These mutually reinforcing theoretical and experimental outcomes substantiate the precision of our modeling schemes, providing new insights for indoor localization in optical propagation environments.

\appendices
\section{The AOA Estimation with the EPM}\label{a-1}

As the EPM, we substitute \eqref{II-0.6b} into \eqref{III-0.1} to obtain new $\hat{r}_{pq}$ and substitute $\hat{r}_{pq}$ into \eqref{III-0.4} to obtain the PDF as 
\begin{equation}\label{IA-0.1}
	\begin{split}
		&f_E(\hat{r}_{pq};r_{pq},\sigma_{r,pq}) 
		=\frac{1}{\sqrt{2\pi}\sigma_{r,pq}} \\
		&\cdotp \mathrm{exp}  \left(-\frac{\left(\hat{r}_{pq}- \frac{G_{\max,p}}{G_{\max,q}} \frac{\alpha_{Ep}\cdotp \mathrm{exp}(2k\theta_j)+\beta_{Ep}\cdotp \mathrm{exp}(k\theta_j)+\gamma_{Ep}}{\alpha_{Eq}\cdotp \mathrm{exp}(2k\theta_j)+\beta_{Eq}\cdotp \mathrm{exp}(k\theta_j)+\gamma_{Eq}}\right)^2}{2\sigma^2_{r,pq}}\right),\\ 
	\end{split}
\end{equation} 
which can be treated as the LS estimator to estimate the angle $\theta_j$. According to the LS estimation and \eqref{IA-0.1}, $\mathrm{exp}(k\theta_j)$ is obtained with the following optimization question
\begin{equation}\label{IA-0.2}
	\begin{split}
		\hat{v}_{pq}&=\arg\mathop{\max}\limits_{\mathrm{exp}(k\theta_j)}f_E(\hat{r}_{pq};r_{pq},\sigma_{r,pq})  \\ 
		&=\arg \mathop{\max} \limits_{\mathrm{exp}(k\theta_j)} \ln \left(f_E(\hat{r}_{pq};r_{pq},\sigma_{r,pq})\right)  \\ 
		&= 
		\arg\mathop{\min}\limits_{v_{pq}} 
		\underbrace{\left(\hat{r}_{pq}- \frac{G_{\max,p}(\alpha_{Ep} v_{pq}^2+\beta_{Ep} v_{pq}+\gamma_{Ep})}{G_{\max,q}(\alpha_{Eq} v_{pq}^2+\beta_{Eq} v_{pq}+\gamma_{Eq})}\right)^2}_{h(v_{pq})}
	\end{split}
\end{equation}
where $v_{pq}:= \mathrm{exp}(k\theta_j)$. Taking the derivative of the objective functions of $h(v_{pq})$ and setting them to zero, we obtain two possible minimizers of \eqref{IA-0.2} as 
\begin{equation}\label{IA-0.3}
	\hat{v}_{pq}=	\left\{ \begin{array}{l}
		\hat{v}_{pq-}= \frac{\mu_1-\sqrt{\mu_2}}{\mu_3}\\
		\hat{v}_{pq+}=\frac{\mu_1+\sqrt{\mu_2}}{\mu_3}	\end{array}\right.
\end{equation}
respectively, where
\begin{equation}\label{IA-0.4}
	\begin{split}
		\mu_1&=G_{\max,p}\beta_{Ep}-G_{\max,q}\beta_{Eq}\hat{r}_{pq}; \\  \mu_2&=(G_{\max,p}\beta_{Ep}-G_{\max,q}\beta_{Eq}\hat{r}_{pq})^2 \\ 
		&- 4(G_{\max,q}\alpha_{Eq}\hat{r}_{pq}-G_{\max,p}\alpha_{Ep}) \\
		&\cdot(   G_{\max,q}\gamma_{Eq}\hat{r}_{pq}-G_{\max,p}\gamma_{Ep});\\ \mu_3&=2(G_{\max,q}\alpha_{Eq}\hat{r}_{pq}-G_{\max,p}\alpha_{Ep}).
	\end{split}
\end{equation}
We substitute the estimation of $\hat{v}_{pq}$ in \eqref{IA-0.3} into $\hat{v}_{pq}= \mathrm{exp}(k\hat{\mathrm{\theta}}_{\mathrm{E}j,pq})$, the estimated radiation angle $\hat{\theta}_{j,pq}$ has at most two solutions in terms of the EPM as
\begin{equation}\label{IA-0.5}
	\hat{\mathrm{\theta}}_{\mathrm{E}j,pq}=
	\left\{ \begin{array}{l}
		\hat{\theta}_{\mathrm{E}j,pq-}=\frac{\ln \hat{v}_{pq-}}{k} \\
		\hat{\theta}_{\mathrm{E}j,pq+}=\frac{\ln \hat{v}_{pq+}}{k}
	\end{array}\right.
\end{equation}
in the region $\theta_j \in [0,\pi/2]$ and \eqref{III-0.10} can be obtained successfully.
We substitute two estimation results in \eqref{III-0.10} into \eqref{III-0.15}, the AOA estimation results can be uniquely determined as $\hat{\theta}_{\mathrm{E}j}$ and it can be expressed by taking the Taylor series expansion at $r_{pq}$ as
\begin{equation}\label{IA-0.7}	
	\begin{split}
		\hat{\theta}_{\mathrm{E}j}=&{\frac{\ln\hat{v}_{pq}(\hat{r}_{pq})}{k}}\\
		=&\underbrace{{\frac{\ln v_{pq}({r}_{pq})}{k}}}_{\theta_{\mathrm{E}j}}+\underbrace{\frac{\partial \left(\frac{\ln\hat{v}_{pq}(\hat{r}_{pq})}{k}\right)}{\partial r_{pq}}n_{r,pq}}_{\Delta \theta_{\mathrm{E}j}} 
		+o(n_{r,pq})	
	\end{split}
\end{equation}
where $\Delta \theta_{\mathrm{E}j}$ describes the error of EPM-based AOA estimation; the noise $n_{r,pq}$ has been obtained in \eqref{III-0.2}. Since $o(n_{r,pq})$ is much less than the other items in \eqref{IA-0.7}, it is negligible, and the estimated error can be obtained as
\begin{equation}\label{IA-0.6}
	\begin{split}
		\begin{split}
			&\Delta \theta_{\mathrm{E}j} = \hat{\theta}_{\mathrm{E}j}-{\theta}_{\mathrm{E}j}
			= \frac{\partial}{\partial {r}_{pq}}\left({\frac{\ln{v}_{pq}(r_{pq})}{k}}\right)n_{r,pq}	\\ 
			&=  \frac{G_{\max,q}}{2\mu_3k(\mu_1 + \sqrt{\mu_2}){\ln\left(\frac{\mu_1 + \sqrt{\mu_2}}{\mu_3}\right)}} \\
			& \cdot \bigg(
			\beta_{Eq}\mu_{3} + 2\alpha_{Eq}\mu_{1} + 2\alpha_{Eq}\sqrt{\mu_{2}}  \\
			&~~+
			\frac{\beta_{Eq}\mu_{1}\mu_{3}  +\gamma_{Eq}\mu_{3}^{2}    
				+\alpha_{Eq}\mu_{1}^{2} - \alpha_{Eq}\mu_{2}}{\sqrt{\mu_{2}}}
			\bigg)n_{r,pq} \\
			&= C_E \cdotp n_{r,pq}
		\end{split}
	\end{split}
\end{equation}
where $C_E$ is the scale factor of $n_{r,pq}$. Equation \eqref{IA-0.6} describe the relationship between $\Delta \theta_{\mathrm{E}j}$ and $n_{r,pq}$ and we obtain $\Delta \theta_{\mathrm{E}j}\sim\mathcal{N}(0,\sigma^2_{\Delta \theta_{Ej}})$.
Similarly, we substitute $j=1,2,3,4$ into \eqref{IA-0.7} to obtain $\hat{\boldsymbol{\theta}}_E =\boldsymbol{\theta}_E +\Delta \boldsymbol{\theta}_E$.

\bibliographystyle{IEEEtran}
\bibliography{LED_VLP}
	
\end{document}